\documentclass[journal=acsami,manuscript=article]{achemso}

\usepackage[version=3]{mhchem} 

\author{Johanna Byloff}
\affiliation{Empa, Swiss Federal Laboratories for Materials Science and Technology, Laboratory for Mechanics of Materials and Nanostructures, Feuerwerkerstrasse 39, Thun, 3603, Switzerland}
\alsoaffiliation{Laboratory for Nanometallurgy, ETH Zurich, Vladimir\textendash Prelog\textendash Weg 5, Zurich, 8093, Switzerland}
\author{Vivek Devulapalli}
\affiliation{Empa, Swiss Federal Laboratories for Materials Science and Technology, Laboratory for Mechanics of Materials and Nanostructures, Feuerwerkerstrasse 39, Thun, 3603, Switzerland}
\author{Claus O. W. Trost}
\affiliation{Erich Schmid Institute of Materials Science, Austrian Academy of Sciences, Jahnstraße 12, Leoben, 8700, Austria}
\author{Rebecca Janknecht}
\affiliation{Empa, Swiss Federal Laboratories for Materials Science and Technology, Laboratory for Multifunctional Materials and Interfaces, Feuerwerkerstrasse 39, Thun, 3603, Switzerland}
\author{Stephan S. A. Gerstl}
\affiliation{ETH Zurich, Scientific Center for Optical and Electron Microscopy, 8093 Zurich, Switzerland}
\author{Alla Sologubenko}
\affiliation{ETH Zurich, Scientific Center for Optical and Electron Microscopy, 8093 Zurich, Switzerland}
\author{Barbara Putz}
\affiliation{Empa, Swiss Federal Laboratories for Materials Science and Technology, Laboratory for Multifunctional Materials and Interfaces, Feuerwerkerstrasse 39, Thun, 3603, Switzerland}
\alsoaffiliation{Department of Materials Science, Montanuniversität Leoben, Franz Josef Straße 18, Leoben, A\textendash 8700, Austria}
\email{barbara.putz@empa.ch}
\title{Linking Nanoscale Interlayer Structure to Macroscopic Adhesion for Metal–Polymer Interface Design}

\abbreviations{IR,NMR,UV}

\begin{document}

\begin{tocentry}

\includegraphics[width=\linewidth]{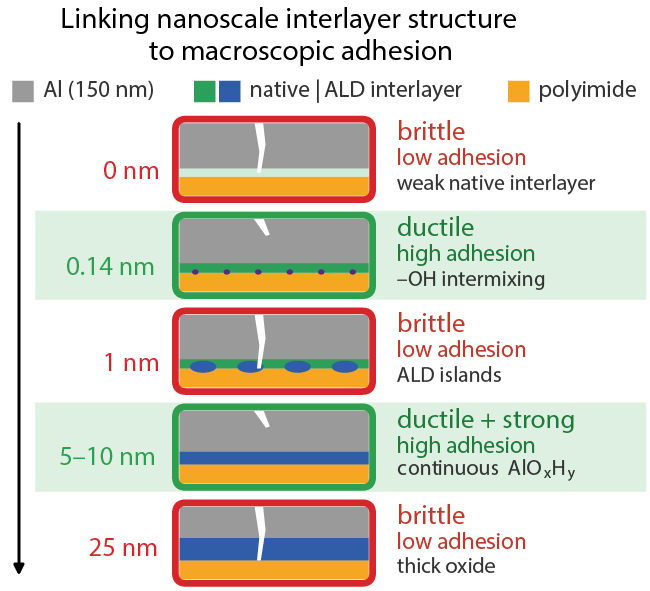}

\end{tocentry}

\begin{abstract}
The mechanical reliability of functional thin-film heterostructures is fundamentally governed by the integrity of their interfaces. The atomic arrangement at and across the interface defines the adhesion between the two phases and is therefore a primary concern in system design. The present work reports the effect of an ultra-thin, atomic layer deposited (ALD) AlO$_x$H$_y$ interlayer (0.14–25 nm thick), introduced between the aluminum film and the polymer, on the particular microstructural configuration of the interface region. The aluminum-polyimide (Al-PI) interface is studied using advanced high-resolution techniques — atom probe tomography (APT) and high-resolution (scanning) transmission electron microscopy (HR-(S)TEM), complemented by electron energy loss spectroscopy (EELS). Four distinctly different regimes of the resulting interfacial phase configuration are identified. Fragmentation analysis confirms that the introduction of an ALD wetting layer with controllable morphology at the Al-PI interface substantially improves adhesive characteristics of the system ($\geq$35\% higher interfacial shear strength and, for the 10 nm interlayer, a 2.7-fold higher adhesion energy). A mechanistic framework with quantitative guidelines for structurally stable metal-polymer systems is provided, enabling applications in flexible electronics and beyond.
\end{abstract}

\section{Introduction}
The structural integrity of metal-polymer thin film systems is critical for a growing range of technologies, from bendable displays and wearable sensors to multilayer interconnect packaging, where polyimide layers electrically isolate metal conductors and vias \cite{liaw_advanced_2012}. Aluminum on polyimide is a particularly widely used combination owing to the abundance and low cost of aluminum, its advantageous electrical and dielectric properties \cite{mwema_properties_2018}, and its strong interfacial adhesion to polyimide \cite{haight_view_1988}, together with the thermal resilience of polyimide up to 400 °C \cite{mckeen_polyimides_2017}, which markedly simplifies system production and optimization. However, structural failure of the functional elements during deformation — whether through film cracking or interfacial delamination — remains a persistent bottleneck that constrains the processing parameters and limits the overall performance and lifetime of such systems \cite{lucchini_delamination_2016}.

The adhesion of a metal film to its substrate determines the degree of strain accommodation and strain relaxation in the system upon deformation. Strong adhesion allows the whole system to deform plastically without delamination or fracture, by distributing the stress field over a large area of the interface and suppressing the formation of stress-concentration sites that cause necking and cracking \cite{nix_yielding_1998, li_delocalizing_2005}. Where bonding is weak, portions of the film decouple from the substrate and fail at markedly lower strains, much like a freestanding foil \cite{li_delocalizing_2005}. Since adhesion is defined by the specific atomic configuration at and across the interface \cite{katnani_effects_1989, yoo_adhesion_1998, lassnig_microstructural_2021}, designing a targeted adhesion state is a complex task that requires a deep understanding of the link between the atomistic nature of the thin interfacial region and the macroscopic properties of the system.

An established strategy for improving the adhesion of the metal thin film to the polymer substrate is the insertion of a wetting interlayer at the interface — usually a thin metallic layer such as Cr \cite{noh_effect_2010}, W \cite{brainard_adhesion_nodate}, Mo \cite{lee_effect_2011}, or Ta \cite{buchwalter_tantalum_1993}\cite{lu_metal_2007}. Although such interlayers can substantially increase the peel/scratch resistance and modify the adhesion energy of the system through a higher interfacial bond concentration \cite{patterer_bond_2024}, their crystalline character and inherent brittleness lead to fracture at low strains and promote the formation of stress-concentration sites that compromise the integrity of the whole system \cite{cordill_improved_2021, marx_influence_2015, putz_improved_2015, putz_two-stage_2018, patterer_bond_2022}. Subjecting the polymer surface to a plasma discharge treatment prior to metal deposition offers an alternative route to improved metal-polymer adhesion. Plasma treatment, however, risks transmitting surface roughness to the metal film at low film thicknesses and can fragment polymer chains in the near-surface volume adjacent to the interface. \cite{collaud_surface_1993}. This damage leads to unpredictable, time-dependent adhesion phenomena, including complete adhesion loss and delamination. 

Introducing a wetting interlayer at the metal-polymer interface thus remains a valid strategy for optimizing adhesion, provided the atomic configuration of the interlayer is stable under deformation and wets both metal and polymer well. Amorphous interlayers, either forming naturally in certain metal-polymer systems or deliberately introduced in others, present a promising solution. For certain material combinations, including Al\textendash polyimide \cite{atanasoska_xps_1990}, Ti-polyimide \cite{chung_study_nodate, taylor_elevated_2013}, and Cr-polyimide\cite{yamazaki_interfacial_1994}, an amorphous, $\sim$5 nm-thick interlayer forms innately at the interface under specific processing conditions, as metal atoms react with carbonyl groups on the polymer surface to yield an intermixed Me\textendash O\textendash C complex \cite{huang_interface_2013, selmani_theoretical_1990, atanasoska_aluminumpolyimide_1987, atanasoska_xps_1990, bartha_photoemission_1985, tong_interfacial_1997, tsai_properties_2011, oh_dislocation_2011, putz_situ_2023}. Such intermixed layers are thermally stable \cite{putz_interfacial_2018} and mechanically beneficial \cite{taylor_elevated_2013}: in-situ TEM straining has shown that dislocations generated in the Al film are annihilated at the interface, sustaining plasticity without embrittlement \cite{oh_dislocation_2011}. However, the quality of this native interlayer depends on the deposition process and substrate chemistry. Room-temperature sputtering \cite{byloff_atomic_2025}, non-UHV process conditions \cite{vasile_aluminum_1989}, and polymer substrates that lack reactive surface sites (e.g. fluorinated ethylene propylene) \cite{du_study_1995} all yield interfaces with reduced adhesion of the metal film to the polymer substrate, inferior mechanical response, and limited thermal stability \cite{putz_mechanical_2020}. This sensitivity of native interlayer formation to processing parameters emphasizes the need for a dedicated, controllable, and reliable interface engineering strategy.

Two recent studies by this group reported that a 5 nm amorphous (am)-AlO$_{x}$H$_{y}$ atomic layer deposited (ALD) interlayer compensates unfavorable sputter conditions, facilitates ductility in nanocrystalline Al films, and extends the strain range over which electrical conductivity is maintained\cite{byloff_atomic_2025}. Varying interlayer thickness from 0.14 to 25 nm produces a strikingly non-monotonic electro-mechanical response from the metal thin film that can be captured by a modulation-ratio design parameter\cite{byloff_mechanics_nodate}. However, the interfacial mechanisms underlying this non-monotonic behavior remain an open question. Linking nanoscale interlayer structure to macroscopic adhesive properties across the full thickness range remains unexplored. 

A separate challenge concerns the quantitative assessment of adhesion itself. Reported adhesion energies $\Gamma$ for metal-polymer systems range between \textit{$\Gamma = 2–200~Jm^{-2}$} \cite{evans_fracture_1990}, depending strongly on the metal-polymer pair and the measurement technique. Established quantitative methods such as tensile induced delamination (TID) \cite{cordill_adhesion_2010} and miniaturized peel testing \cite{frank_relationship_2009, bhavanam_development_2020} were developed primarily for brittle films on compliant or brittle substrates, do not account for plastic energy dissipation during deformation \cite{cordill_adhesion_2010}, or have limited sample statistics \cite{lassnig_microstructural_2021}. For ductile films that suppress large-scale delamination — precisely the systems of greatest practical interest — extensive plastic deformation and the resulting small buckle features place these systems outside the assumptions of conventional adhesion energy models. Alternative descriptors that link measurable crack and delamination morphology to interface quality are therefore needed. Quantifying adhesion in ductile metal-polymer systems thus remains an open problem that hampers the direct comparison of interlayer design strategies and motivates the descriptor-based approach proposed in the present work.

In the present study, we address both challenges — interfacial mechanism and quantitative adhesion assessment — by correlating the nanoscale interface structure with adhesive properties and crack morphology across two orders of magnitude of ALD interlayer thickness (0.14\textendash25 nm). Combining two- and three-dimensional high-resolution chemical and structural microscopy together with quantitative adhesion analysis \cite{cordill_adhesion_2010} of the Al/interlayer/PI systems, we identify four distinct interfacial regimes: (i) native Al–O–C intermixing (no ALD interlayer), (ii) functionalization-enhanced native intermixing (single ALD cycle, 0.14 nm), (iii) a bimodal interface in which discrete ALD islands coexist with native intermixing (sub-coalescence ALD, 1 nm), and (iv) a continuous ALD interlayer that replaces native intermixing entirely ($\geq$5 nm) and, above a critical thickness, undergoes an intrinsic ductile-to-brittle transition. We demonstrate that buckle geometry serves as a quantitative fingerprint of interface quality, derive interfacial properties from crack patterns, and establish a mechanistic interface formation model that explains the non-monotonic interlayer thickness dependence of adhesion and previously reported electro-mechanical performance. We show that an optimal thickness window of 5\textendash 10 nm breaks the adhesion-ductility tradeoff, increasing interfacial shear strength by $\geq$35\% while maintaining ductile deformation. By connecting adhesive failure with thickness-dependent interface formation mechanisms, we establish a predictive link between nanoscale interlayer structure and macroscopic adhesive properties, enabling the derivation of design criteria for reliable metal-polymer interfaces.

\section{Results}
\subsection{Structural and chemical characterization}

\begin{figure*}
\centering
{\includegraphics[width=\textwidth]{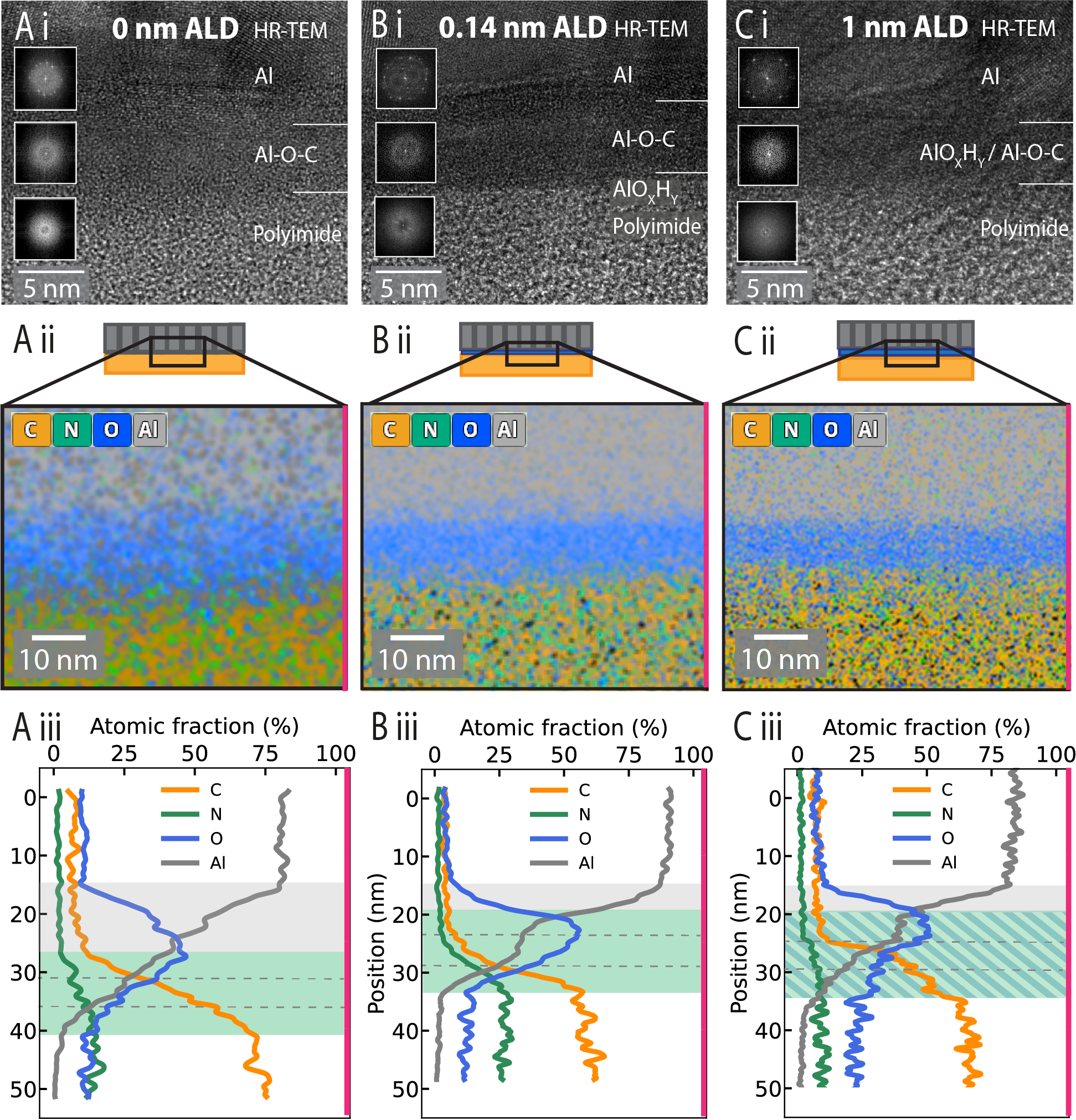}}
\caption{Cross-sectional TEM analysis of the interfacial region in Al/interlayer(IL)/PI samples at low ALD thicknesses. (i) HR-TEM images with fast Fourier transform (FFT) patterns shown as square inlays to ascertain crystallinity of the respective region. (ii and iii) EDS maps and line scans showing elemental fractions of C, N, O and Al across the interface. Important sub-regions in the interfacial region (iii) are underlaid in different colors with further explanation in the text. Dashed grey lines mark the expected position and layer thickness without broadening artifacts. A: no ALD interlayer (Al/PI reference), native IL formed through intermixing of Al with the polyimide substrate. B: 0.14 nm ALD IL system. C: 1 nm ALD IL system.}
\label{fig:tem-images-thin}
\end{figure*}

\begin{figure*}
\centering
{\includegraphics[width=\textwidth]{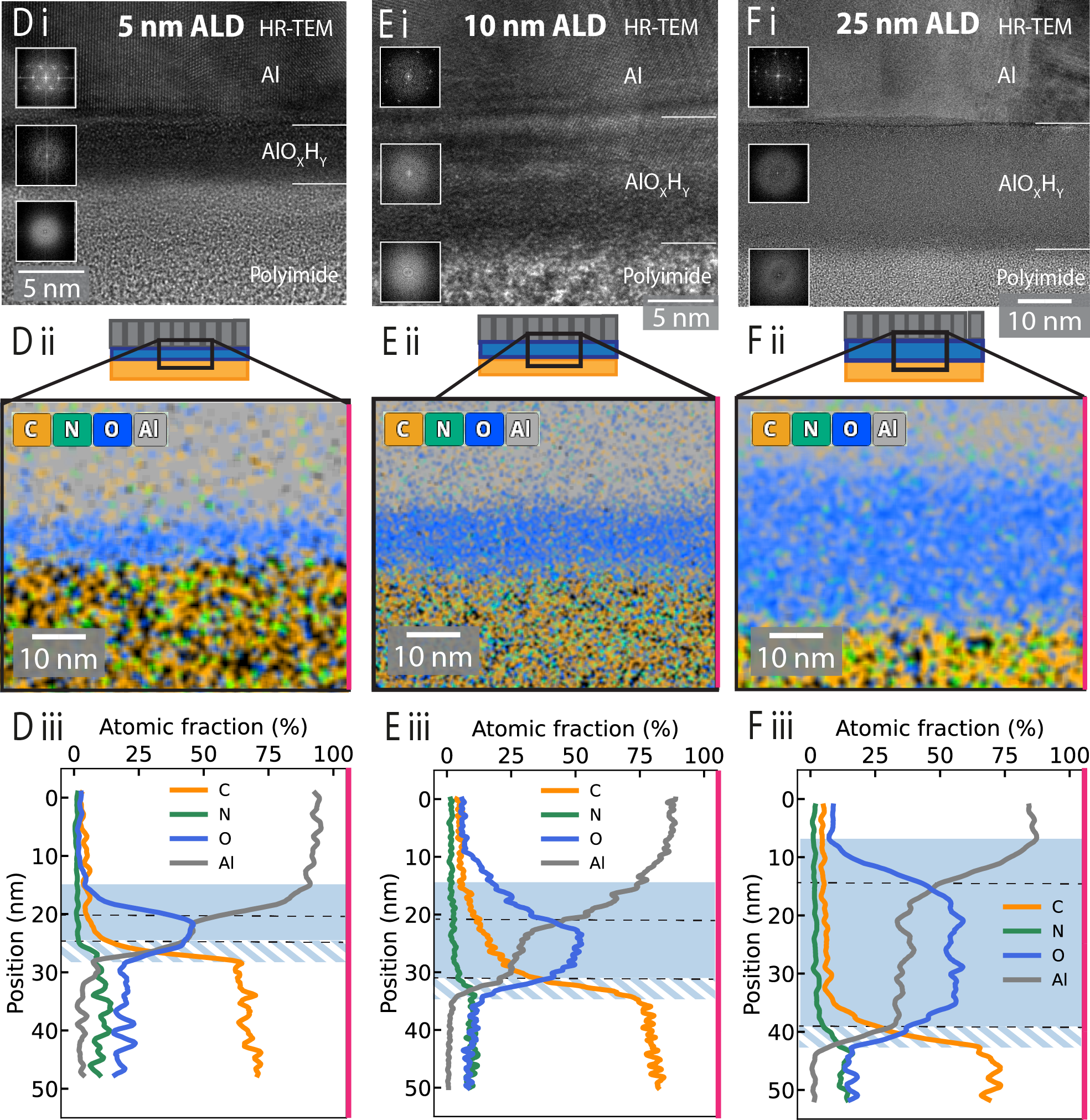}}
\caption{Cross-sectional TEM analysis of the interfacial region in Al/interlayer(IL)/PI samples at high ALD thicknesses. (i) HR-TEM images with FFT patterns shown as square inlays to ascertain crystallinity of the respective region. (ii and iii) EDS maps and line scans showing elemental fractions of C, N, O and Al across the interface. D: 5 nm ALD IL. E: 10 nm ALD IL. F: 25 nm ALD IL. The artificial ALD IL is marked in blue in the line profiles. Black dashed lines mark the ALD layer width without broadening artifacts. A possible vapor phase infiltration (VPI) zone is marked with a striped blue-white area. Note the different length scale in F i.}
\label{fig:tem-images-thick}
\end{figure*}

Al films were deposited on bare polyimide (PI) and on PI with ALD interlayers (IL) of varying thickness, using hybrid ALD–PVD deposition. Figures \ref{fig:tem-images-thin} and \ref{fig:tem-images-thick} summarize the high-resolution (S)TEM analysis of the six Al-PI systems, prepared in cross-section geometry by FIB milling, with nominal ALD interlayer thicknesses of 0, 0.14, 1, 5, 10, and 25 nm.  This region of interest between the PI substrate and the crystalline Al is described as a function of ALD thickness in terms of total thickness, global chemistry, and local chemistry. The HR-TEM images in the first rows of Figures 1 and 2 show the amorphous polyimide, the interfacial (Al-O-C / AlO$_x$H$_y$) region, and the crystalline Al film, together with the corresponding fast Fourier transform (FFT) patterns. The distinct morphologies and FFT patterns evidence the different phase states of the three regions, although FFT analysis can only qualitatively distinguish crystalline from amorphous structures. Comparing the micrographs across the thickness series reveals a clear evolution of the interfacial morphology: with increasing ALD thickness, the Al / interlayer / PI boundaries become sharper and more clearly defined (white horizontal lines mark the boundaries in the images), indicating an increasingly stable and well-developed interlayer phase and, thereby, of the bilayer system as a whole. Interface (IF) thicknesses, defined as the region between crystalline Al and amorphous PI, measured from HR-TEM images (Figures \ref{fig:tem-images-thin} and \ref{fig:tem-images-thick} i) are given in Table~\ref{tab:IL_thickness}.

\begin{table}[h]
\centering
\caption{Interface thickness measurements for different ALD cycle numbers.}
\label{tab:IL_thickness}
\begin{tabular}{l c c c c c c}
\hline
ALD cycles & 0 & 1 & 7 & 35 & 70 & 175 \\
\hline
nominal IL thickness & 0\,nm & 0.14\,nm & 1\,nm & 5\,nm & 10\,nm & 25\,nm \\
\hline
IF thickness [nm] & $5.6 \pm 0.9$ & $4.5 \pm 0.6$ & $3.8 \pm 0.8$ & $5.0 \pm 0.3$ & $10.5 \pm 0.5$ & $25.2 \pm 0.4$ \\
\hline
\end{tabular}
\end{table}

For the 0 nm (reference), the observed interfacial region corresponds to the naturally forming Al\textendash O\textendash C interlayer (Figure \ref{fig:tem-images-thin} A), comparable in thickness to literature values \cite{oh_dislocation_2011, putz_electromechanical_2022, putz_influence_2017}. For nominally 0.14 nm and 1 nm thick ALD interlayers, the measured interlayer thickness from HR-TEM exceeds the nominal thickness projected from growth per cycle (GPC) alone \cite{valdesueiro_gas-phase_2015}, indicating that native Al–O–C intermixing contributes to the total interface width. For the 5, 10, and 25 nm samples (35, 70, and 175 cycles), interlayer thicknesses measured match the nominal GPC projections, indicating that in these systems interface formation is dominated by the ALD-grown phase, which forms as a stable layer confined to a very thin zone at the Al-PI interface. Fast Fourier transform (FFT) analysis (insets in Figure \ref{fig:tem-images-thin} and \ref{fig:tem-images-thick} i) confirms the amorphous character of the interfacial region in all specimens. 

The elemental distribution across the Al-PI interface zone was mapped for all specimens by EDS spectrum imaging as a function of ALD interlayer thickness. The second rows of Figures \ref{fig:tem-images-thin} and \ref{fig:tem-images-thick} (ii) show color overlays of the elemental maps extracted from the drift-corrected EDS SIs (spectrum image, C, orange; N, green; O, blue; Al, grey). The overlays demonstrate a distinct effect of the ALD interlayer thickness on the phase configuration established within the Al-PI interface zone. The third rows of Figures \ref{fig:tem-images-thin} and \ref{fig:tem-images-thick} (iii) show the corresponding elemental profiles averaged over the width of the maps. In all six specimens, the bottom edge of the Al film is marked by a concurrent decrease of the Al and increase of the O signal, while the top surface of the polyimide substrate is evidenced by the plateaus of the C and N signals, which can be unambiguously attributed to the polymer. Between these terminals lies the interaction zone — the adhesion zone. The modulation of the oxygen signal across this interaction zone is the most indicative feature of the phase state
adopted by the interface region in each specimen; grey dashed horizontal lines mark the interlayer position and thickness expected from the HR-TEM images. In addition, the profiles for 0-1 nm ALD thicknesses show a narrow region in which the O and Al signals plateau concurrently, presumably indicating the formation of an aluminum oxide phase; comparable oxide formation (without carbon) has been reported previously at the Al-polyimide interface \cite{vasile_aluminum_1989}. 

For 0–1 nm ALD thicknesses (Figures \ref{fig:tem-images-thin} A–C ii–iii) STEM-EDS indicates extensive intermixing at the interface with an intermixing region 20–25 nm in thickness. The apparent increased interface thickness in STEM-EDS compared to HR-TEM is due to the geometric projection of the inclined layer, whereby the beam-sensitive polyimide substrate hinders precise normal alignment. Furthermore, beam–specimen interactions cause beam broadening \cite{gauvin_universal_2016}, which manifests itself, e.g., as a Gaussian composition profile of oxygen (Figure \ref{fig:tem-images-thick} D iii). In this thickness regime (0-1 nm ALD), regions attributed to the native Al-O-C interlayer are highlighted in green, while striped white/blue indicates a possible ALD AlO$_x$H$_y$ contribution in the 1 nm system. Grey regions (0-1 nm ALD system in Figure \ref{fig:tem-images-thin} A-C iii) could be related to the oxidation of the Al–O–C complex. Notably, the oxidized (grey) region is markedly thicker (10 nm compared to 5 nm) in the 0 nm IL system compared to the 0.14 and 1 nm systems. 

The spatial localization of all four measured elements within the interlayer increases with ALD interlayer thickness — the signal modulations in the profiles become steeper and better defined — indicating an increasingly stable phase configuration within the adhesion zone, a thin, virtually two-dimensional slice of material at the Al-PI interface. Since hydrogen cannot be detected by EDS, the elemental composition of the ALD interlayer was additionally determined by Rutherford backscattering (RBS) / elastic recoil detection analysis (ERDA) as 48.2 at\% O, 18.2 at\% Al, 31.2 at\% H, and 2.6 at\% C. The elevated H content is comparable to ALD depositions performed at RT \cite{cancellieri_effect_2024}, and the residual carbon content could originate from ligands of organometallic precursors \cite{sperling_atomic_2020}. 

For the 5-25 nm systems (Figure \ref{fig:tem-images-thick} D-F ii-iii), STEM-EDS profiles match the expected ALD IL thickness once beam spreading/sample tilt effects have been taken into account. For these systems, regions highlighted in blue indicate the ALD interlayer, while striped white/blue indicates possible vapor phase infiltration (VPI) into the polymer substrate. However, due to the geometric projection of the inclined interlayer and beam-induced signal spreading, an unambiguous quantification of this effect from STEM-EDS measurements alone is not possible.

\begin{figure}
    \centering
    \includegraphics[width=\linewidth]{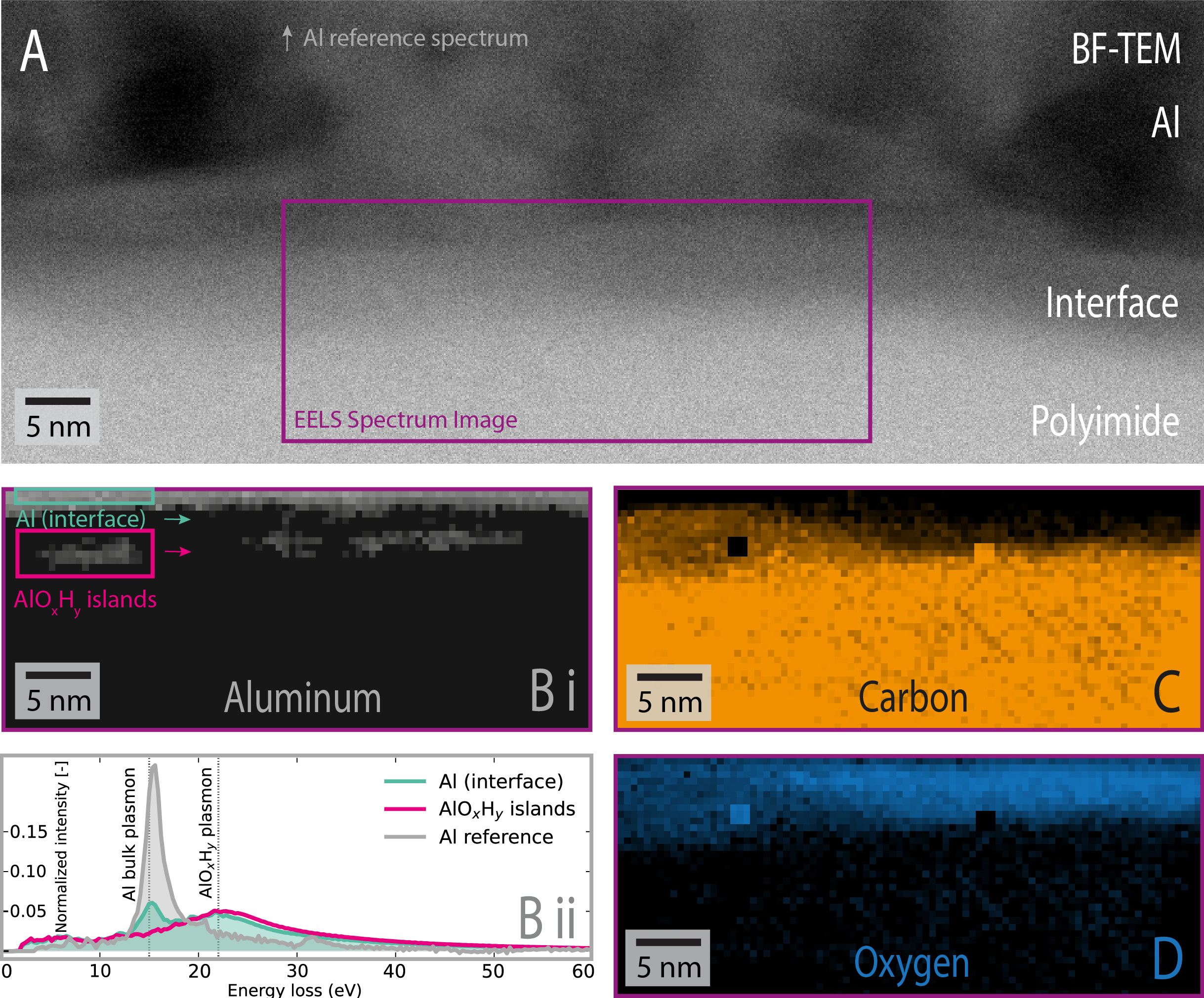}
    \caption{EELS analysis of 1 nm interlayer sample. A: Bright-field (BF)-TEM overview of interfacial region. The spectrum image (SI) region is marked with a violet frame. An Al reference spectrum was taken from a grain in the center of the Al layer (not pictured). B i: Al compositional map with Al at the interface marked in turquoise and AlO$_x$H$_y$ islands marked in pink. B ii: Low-loss (LL) region spectra taken from the Al in-grain reference spectrum (grey), across the Al interfacial region (turquoise), and across the AlO$_x$H$_y$ island region (pink). Spectra were normalized by their integrated intensity in the 5-50 eV region. The Al bulk (E$_p$ = 15.0 eV) and the AlO$_x$H$_y$ (E$_p$ = 22 eV) plasmon peaks are marked with black dotted horizontal lines. Note that the AlO$_x$H$_y$ island region shows no metallic bulk Al plasmon peak. C: Carbon compositional map. D: Oxygen compositional map. The inhomogeneity in the interface in the C and O maps stems from varying substrate roughness throughout the TEM lamella. The high/low intensity pixels in both spectra are X-ray interference artifacts.}
    \label{fig:EELS}
\end{figure}

Electron energy loss spectroscopy (EELS) \cite{egerton_electron_2008} was employed to characterize the phase configuration in the adhesion zone of the 1 nm ALD specimen in more detail (Figure \ref{fig:EELS}), motivated by HR-(S)TEM observations of small, elongated island-like features within the interaction zone (not shown). The Al compositional map (Figure \ref{fig:EELS} B i) extracted from the spectrum image reveals such islands directly below the Al film interface, distinctly separated from the continuous top Al layer. Figure \ref{fig:EELS} B ii compares low-loss spectra acquired from an Al grain well within the layer (reference, grey), from the Al interfacial region (turquoise), and from the island region (pink); the characteristic plasmon energies (E$_{p,Al-metal}$ = 15 eV \cite{egerton_electron_2008}, E$_{p,AlO_xH_y}$ = 22 eV \cite{prange_electronic_2018} are marked. The Al reference exhibits a pronounced metal bulk plasmon peak at 15 eV, which is attenuated in the Al interface region and absent in the Al island region. Both the Al interface and island region show a broad plasmon peak at 22 eV, identifying the islands as predominantly oxidized AlO$_x$H$_y$ rather than metallic Al. The oxygen compositional map (Figure \ref{fig:EELS} D) shows oxygen concentrated in a band coincident with the island region at the interface. The horizontal inhomogeneity in the interface in the C and O maps (Figure \ref{fig:EELS} C, D) stems from varying substrate roughness throughout the TEM lamella. Note that the oxygen signal in the compositional map is comparatively weak, as the O K ionization edge at $\sim$532 eV lies far above the low-loss region and is characterized by a small inelastic scattering cross-section superimposed on a high spectral background, yielding a low signal-to-background ratio relative to lower-energy edges \cite{egerton_electron_2008}. 

\begin{figure}
    \centering
    \includegraphics[width=0.7\linewidth]{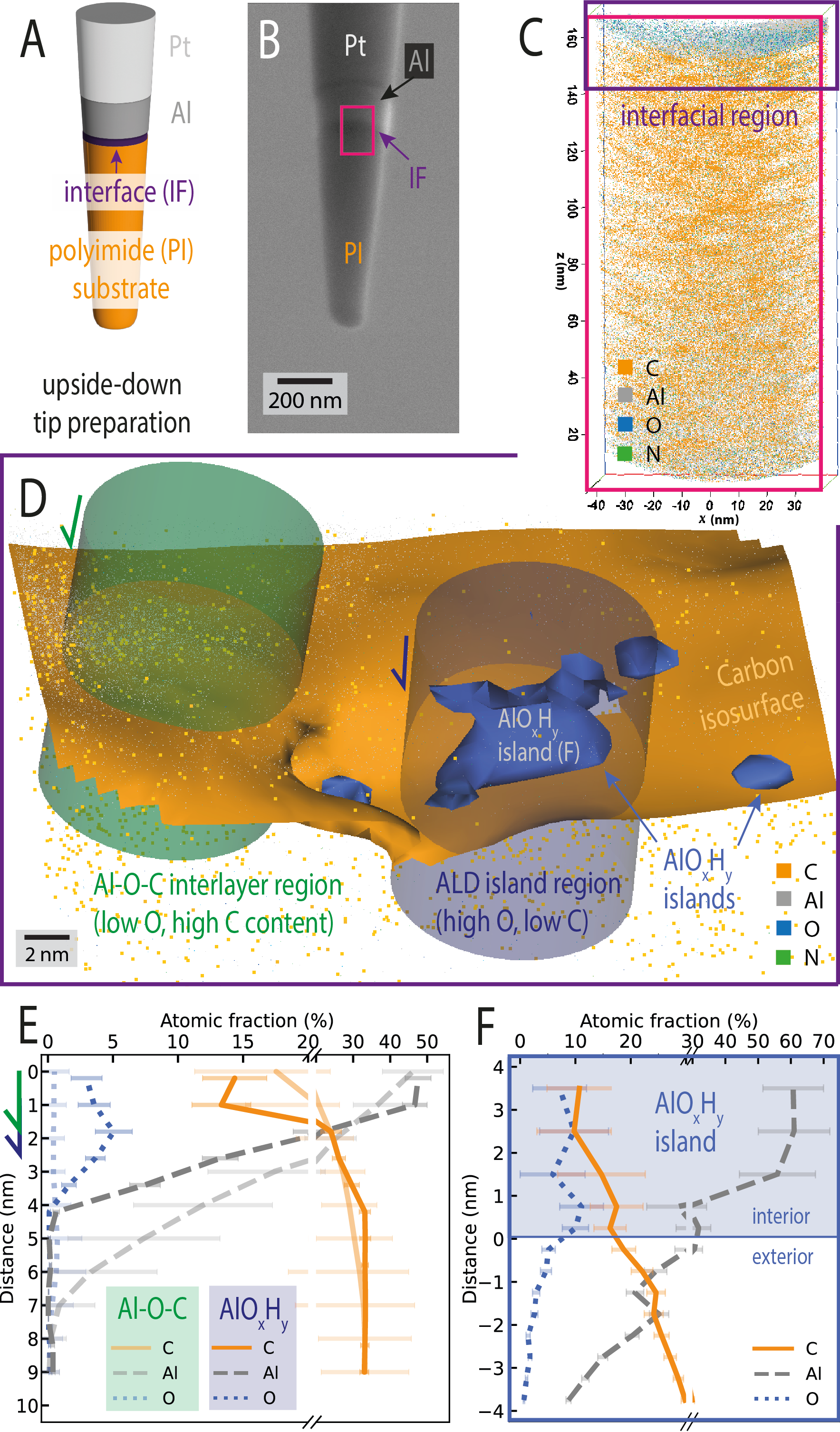}
    \caption{Atom probe tomography (APT) analysis of the 1 nm ALD interlayer (IL) system. A: schematic of upside-down tip preparation, with the Al layer facing the Si/Pt post. B: SEM image of prepared tip before final annular milling. C: APT reconstruction of Al-IL-PI tip. D: reconstruction of the interfacial region with two composition cylinders for low (green, native IL) and high (blue, ALD islands) oxygen concentrations. E: Out-of-plane composition profiles for Al-O-C and AlO$_x$H$_y$ regions. F: Isosurface proxigram showing elemental composition within (positive distance) and outside (negative distance) a single ALD island.}
    \label{fig:APT}
\end{figure}

To resolve remaining questions regarding interface heterogeneity, atom probe tomography, \cite{devaraj_three-dimensional_2018} which provides 3D
compositional resolution at the sub-nm scale, was employed on the 1 nm interlayer system (Figure \ref{fig:APT}). To our knowledge, this is the first APT analysis of a metal-polyimide interface. Specimens were prepared in an inverted geometry (Fig.~\ref{fig:APT} A, B) to mitigate tip fracture during field evaporation, given the substantial disparity in evaporation fields between Al (25-35~V/nm \cite{peralta_mapping_2013}) and the organic polymer substrate (5-8~V/nm \cite{dietrich_evaporation_2020}). The full specimen apex with the interfacial region marked in purple is shown in Figure \ref{fig:APT} C. A close-up (Fig.~\ref{fig:APT}D) visualizes C (24~at.\%, orange iso-concentration surface (isosurface), chosen to approximate the polymer surface), and O (3.6~at.\%, blue isosurface) throughout the interface, with higher-oxygen regions present in the vicinity of the C isosurface. Two representative cylindrical regions of interest (ROIs; 10~nm diameter, 13~nm length), aligned perpendicular to the C isosurface quantify local O and C variations (integrated 1D composition profiles in Fig.~\ref{fig:APT} E). The green (low-O) cylinder shows negligible O (\text{$<$}1~at.\%) and a broad Al distribution extending $\sim$5~nm into the polymer surface. In contrast, the blue (high-O) cylinder exhibits an O peak ($\sim$5~at.\%) with reduced C content and a sharper Al boundary — more than fivefold the local O concentration of the green region. Based on distinctly different elemental profiles, these regions are attributed to native intermixing/interlayer (green) and ALD islands (blue), respectively. Figure \ref{fig:APT}F shows a proximity histogram (proxigram) of the largest high-O region within the blue cylinder, exemplary for the elemental composition within a single ALD island. The average composition is plotted versus the distance from the O isosurface \cite{hellman_analysis_2000}, where positive values (highlighted in blue) indicate the interior of the region. While the concentrations of Al and O increase within this region, the C content decreases. 

\subsection{Adhesion and cracking behavior}

\begin{figure*}
    \centering
    \includegraphics[width=\linewidth]{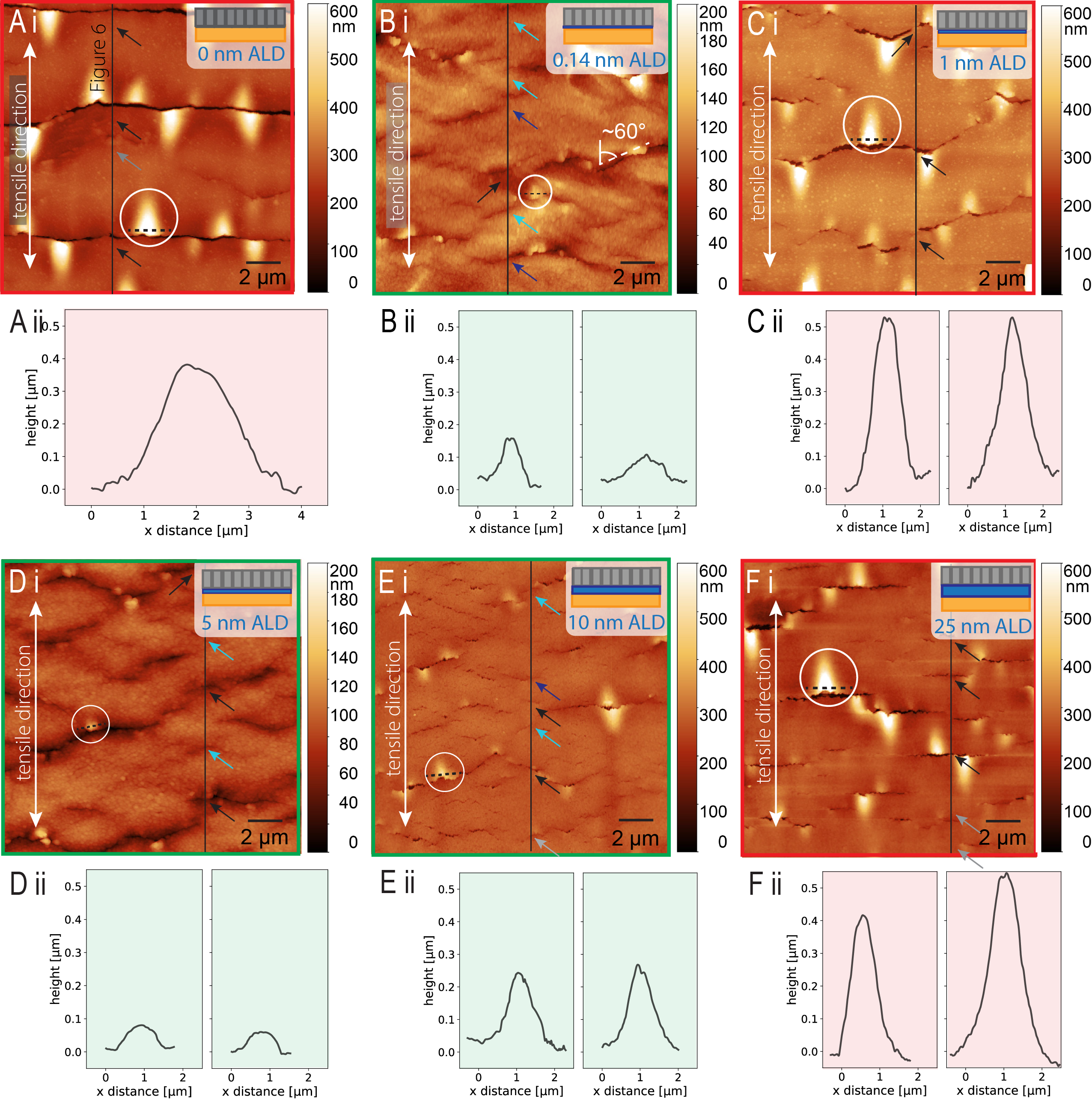}
    \caption{Post\textendash mortem AFM analysis of crack patterns and local delamination for different interlayer (IL) thicknesses. A: no ALD interlayer (Al/PI reference). B: 0.14 nm ALD IL. C: 1 nm ALD IL. D: 5 nm ALD IL. E: 10 nm ALD IL. F: 25 nm ALD IL. (i) AFM images of Al surface after 40 \% applied strain. The tensile direction is marked with a double-headed white arrow. Representative buckles/local delaminations are marked with white circles. (ii) Representative extracted surface profiles of buckles. The measured position is marked with black dashed vertical lines in the corresponding AFM images. Note the different height scales for the 0.14 and 5 nm systems, chosen to visualize smaller delaminations. Systems with extensive delamination and crack patterns indicative of brittle failure are marked with a red frame (0, 1, and 25 nm IL), while ductile systems are marked with a green frame (0.14, 5, and 10 nm IL).}
    \label{fig:AFM}
\end{figure*}

The adhesive and fragmentation response of each interlayer system is characterized through four complementary descriptors obtained from a common uniaxial tensile experiment to 40\% applied strain: post-mortem AFM of buckle morphology forming perpendicular to the tensile direction \cite{cordill_adhesion_2010} (Figure \ref{fig:AFM}), locus of failure, crack patterns (Figure \ref{fig:crack_profiles}), and in-situ electrical resistance during straining (Figure \ref{fig:res}). At such high strains, crack closure due to substrate relaxation upon unloading is
minimal, facilitating the fragmentation analysis. 

Post-mortem AFM images and representative buckle surface profiles are shown in Figure \ref{fig:AFM}. Despite their different interface structures, the 0, 1, and 25 nm interlayer film systems exhibit similar delamination behavior: extensive buckling is observed, with large buckles with a triangular footprint, marked with white circles in Figure \ref{fig:AFM} A, C, and F. From the buckle geometry, adhesion energies can be calculated using the tensile induced delamination (TID) model \cite{cordill_adhesion_2010}, developed for brittle single- and bi-layer films on compliant substrates. Adhesion energies were calculated as $\Gamma_{0nm}$ = 13.4 ± 3.1 $J/m^2$, $\Gamma_{1nm}$ = 18.4 ± 3.1 $J/m^2$, and $\Gamma_{25nm}$ = 32.9 ± 3.5 $J/m^2$. The corresponding adhesion plots and analysis are reported in the supplementary information in Figure S2. 

For the 0.14 nm, 5, and 10 nm systems (see Figure \ref{fig:AFM} B, D, E), buckles are fewer in number and reduced in size. As anticipated from the geometric requirements of the TID model (see Experimental section), only the 10 nm system produced buckles suitable for adhesion energy calculation ($\Gamma_{10nm}$ = 36.7 ± 3.3 $J/m^2$), marking it a transitional case with respect to adhesion. The 0.14 and 5 nm systems only show small round features (see Figure \ref{fig:AFM} B ii and D ii).

\begin{figure*}
    \centering
    \includegraphics[width=0.7\linewidth]{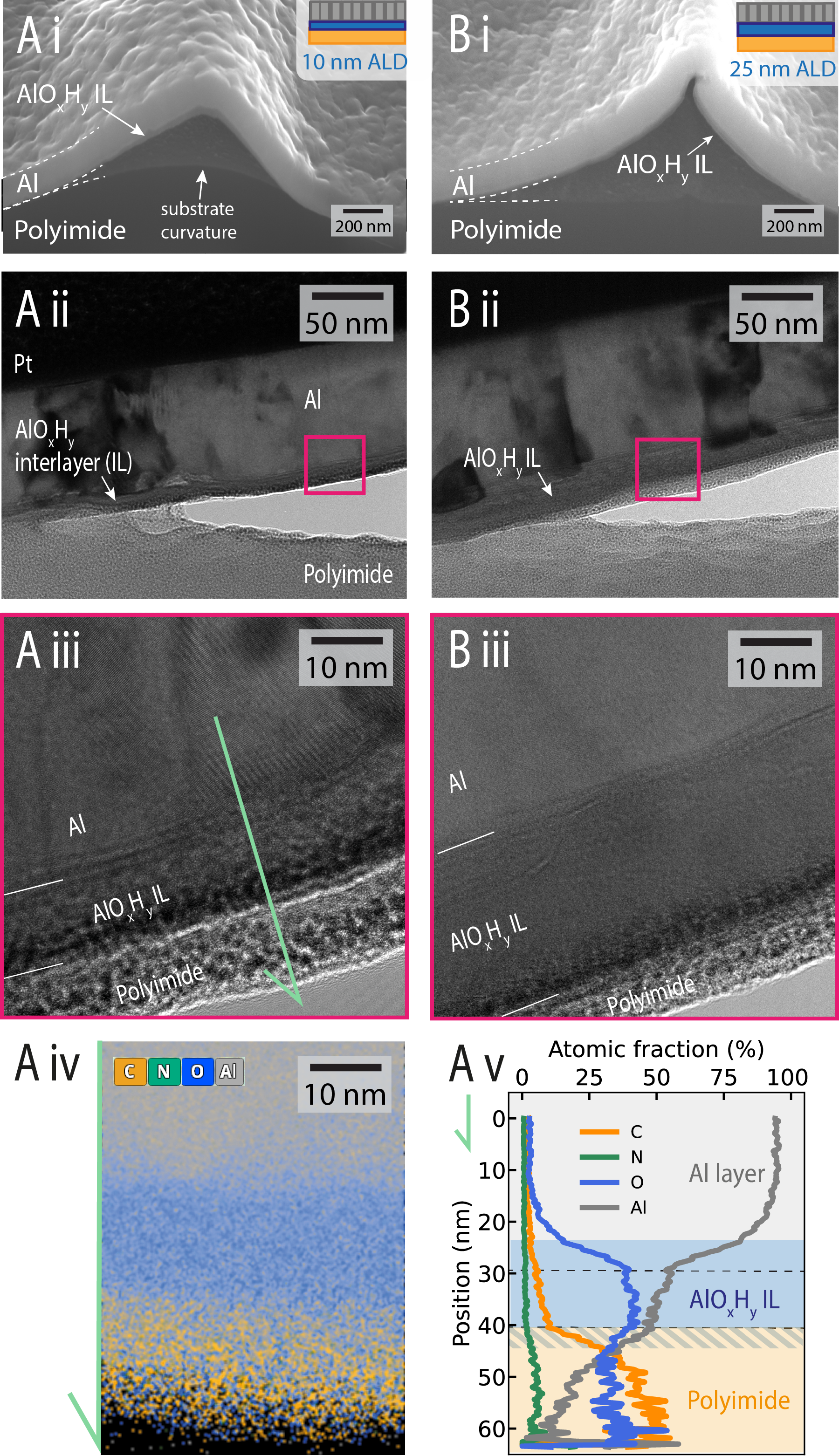}
    \caption{Cross-sectional SEM and TEM analysis of locally delaminated regions (buckles) for the 10 (A) and 25 nm (B) ALD interlayer systems. (i) SEM cross-sectional overview. (ii) TEM buckle micrographs of delaminated corner. (iii) Zoom-in on delaminated section of the film. (iv and v) EDS map and linescan of the 10 nm system to confirm delamination within the polymer, with elemental fractions of C, N, O, and Al across the delaminated interface.}
    \label{fig:TEM_delamination}
\end{figure*}

\begin{figure*}
    \centering
    \includegraphics[width=\linewidth]{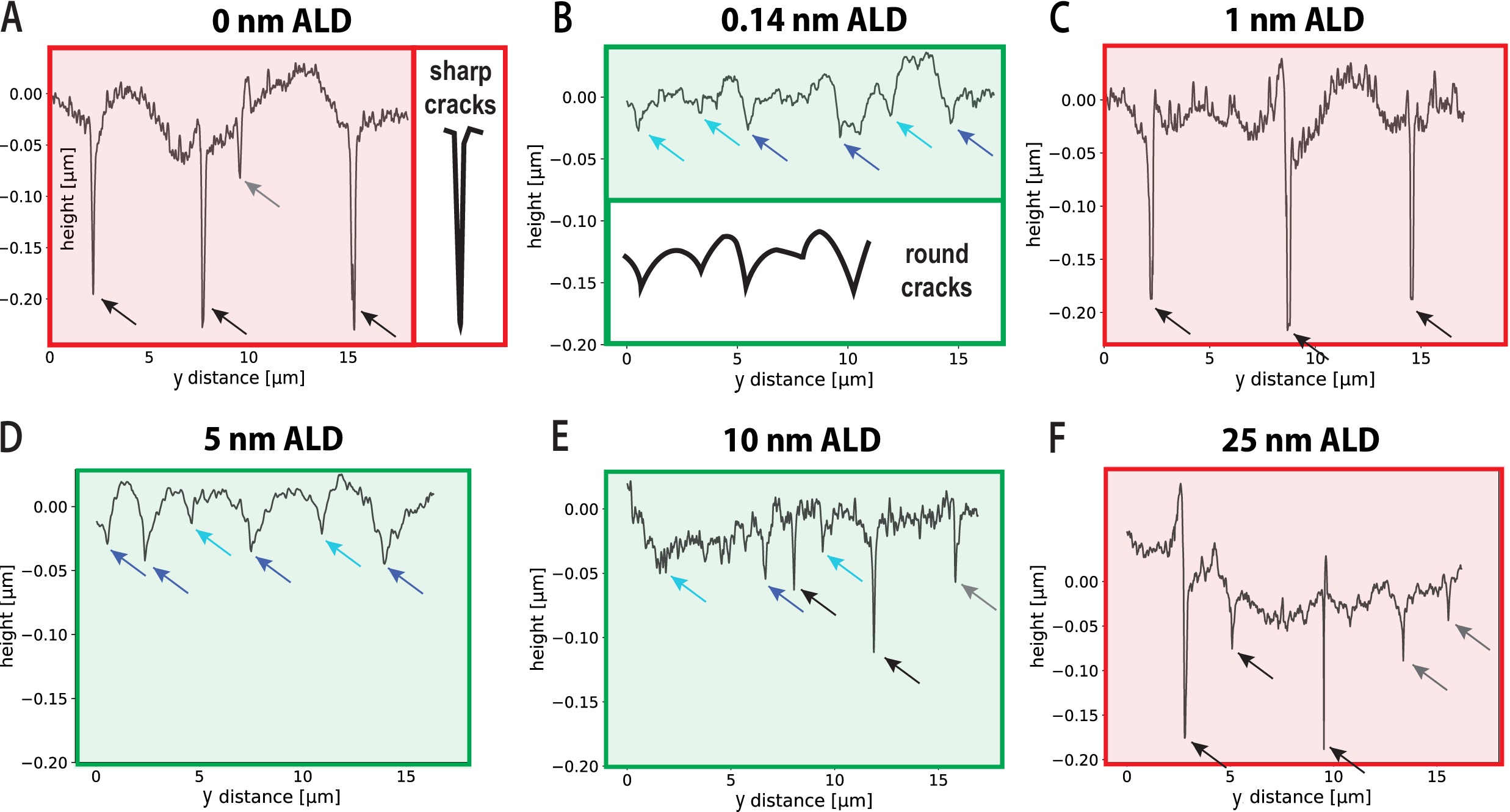}
    \caption{Representative post\textendash mortem AFM surface profiles of crack patterns for different interlayer (IL) thicknesses. A: no ALD interlayer (Al/PI reference). B: 0.14 nm ALD IL. C: 1 nm ALD IL. D: 5 nm ALD IL. E: 10 nm ALD IL. F: 25 nm ALD IL. Black and grey arrows mark cracks with steep crack flanks, while dark and light blue arrows mark cracks with round crack flanks. Black and dark blue arrows denote cracks that meet a through-thickness crack criterion. Systems with crack patterns indicative of brittle failure are marked with a red frame (0, 1, and 25 nm IL), while ductile systems are marked with a green frame (0.14, 5, and 10 nm IL).}
    \label{fig:crack_profiles}
\end{figure*}

\begin{figure*}
    \centering
    \includegraphics[width=0.9\linewidth]{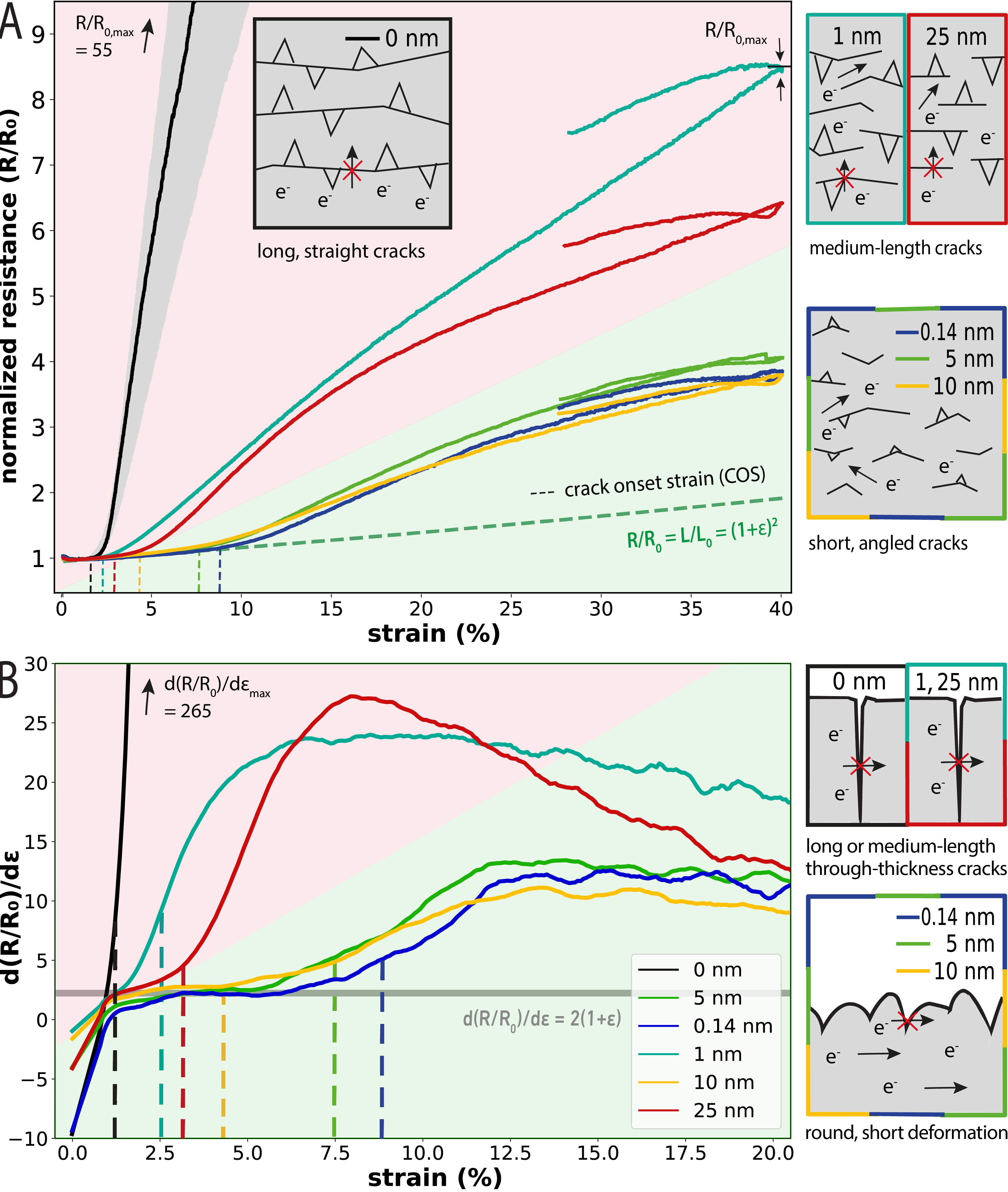}
    \caption{Normalized resistance ($R/R_0$) curves (A) and their derivative (B, shown from 0-20\%) during tensile straining for Al films with ALD interlayer thicknesses of 0-25 nm. For the 0 nm reference sample, the average standard error taken from three measurements is marked with a gray area. For the other systems, the standard error lies within the marking symbols. Dashed green lines indicate the theoretical resistance increase. For each sample, corresponding dashed lines mark the first deviation from theoretical behavior (crack onset strain, COS). In B, the grey line marks the geometric contribution to $d(R/R_0)/d\varepsilon$. The cracking behavior (length and angle of cracks) is illustrated in a schematic next to the respective curves. As a guide to the eye, red- and green-tinted background regions denote brittle and ductile electro-mechanical behavior.}
    \label{fig:res}
\end{figure*}

Having characterized buckle geometry at the free surface, we next identify the locus of failure beneath the buckles using cross-sectional SEM and TEM (Figure \ref{fig:TEM_delamination}). Two systems with similar interface structures and continuous, readily identifiable interlayer thicknesses (10 and 25 nm ALD) — but for which different amounts of plastic deformation in the metal layer prior to delamination are expected based on the crack patterns — were selected. The SEM cross-sectional overview (Figure \ref{fig:TEM_delamination} A i) reveals extensive substrate curvature under the buckle of the plastically deforming film (10 nm ALD), whereas for the system with reduced ductility (25 nm), the polymer substrate is not deformed. For both systems, TEM analysis of the buckle corner reveals a thin layer of polymer attached to the bottom of the delaminated ALD interlayer, indicative of cohesive failure within the polymer surface layer. This is confirmed by an EDS scan of the 10 nm IL system (Figure \ref{fig:TEM_delamination} iv and v). 

Figure \ref{fig:crack_profiles} shows representative surface profiles of crack patterns extracted from post-mortem AFM in Figure \ref{fig:AFM}. Most cracks in the 0, 1, and 25 nm IL systems are through-thickness, with steep crack flanks, marked with black arrows in the surface profiles shown in Figure \ref{fig:crack_profiles} A, C, and F. A $\Delta/h>15\%$ criterion (with $\Delta$ as the measured depth of the crack and \textit{h} the film thickness) was used to distinguish through-thickness cracks. Grey arrows in Figure \ref{fig:crack_profiles} mark brittle cracks that do not (yet) meet the depth criterion. Average saturation crack spacing was measured as $\lambda_{TTC,0nm}$ = 4.41 ± 1.42 $\mu m$, $\lambda_{TTC,1nm}$ = 4.52 ± 1.29 $\mu m$, and $\lambda_{TTC,25nm}$ = 3.69 ± 1.25 $\mu m$. 

In contrast, the zigzagged cracks in the 0.14, 5, and 10 nm systems (see Figure \ref{fig:AFM}) have rounder crack flanks, marked with light and dark blue arrows in Figure \ref{fig:crack_profiles}. Dark blue cracks meet the thickness criterion for through-thickness cracking. Average saturation crack spacing was measured as $\lambda_{def,0.14nm}$ = 3.83 ± 0.69 $\mu m$, $\lambda_{def,5nm}$ = 3.52 ± 1.32 $\mu m$, and $\lambda_{def,10nm}$ = 3.08 ± 1.18 $\mu m$. As with buckling discussed earlier, the 10 nm IL system marks a transition case, with a combination of round and steep crack flanks. 

Crack and buckle morphology capture the post-mortem state of the film, but do not resolve the strain at which damage initiates or its rate of accumulation. We address this with in-situ electrical resistance measurements during uniaxial tensile straining. The corresponding normalized resistance curves and their derivation are shown in Figure \ref{fig:res}. The resistance \textit{R} is expected to increase according to the relation $R/R_0 = (L/L_0)^2 = (1 + \varepsilon)^2$ during loading (constant volume approximation, dashed green line), with $R_0$ the initial resistance, \textit{L} the gauge length, \textit{$L_0$} the initial length, and $\varepsilon$ the applied engineering strain \cite{glushko_electrical_nodate}. Structural damage to the film leads to a deviation of the resistance from the theoretical prediction. This point of damage onset is commonly referred to as crack onset strain (COS), although several damage mechanisms (including cracking, but also necking) can occur. However, the strain at which buckles form cannot be resolved, as they form at crack flanks which are no longer conductive and the Al film continues to conduct even though it is delaminated. To resolve the strain dependence of the damage process more sensitively, the normalized resistance curves were differentiated with respect to strain (Figure~\ref{fig:res} B, shown to 20\% strain). The resulting instantaneous gauge factor $d(R/R_0)/d\varepsilon$ follows the geometric limit (after initial scatter) $2(1+\varepsilon)$ for an intact, plastically deforming metal film \cite{glushko_electrical_nodate, macionczyk_tensile_1999}, and departs from this baseline once damage-induced resistance changes outpace the geometric contribution. Two features of the derivative curves are extracted for each ALD interlayer thickness: the peak value $d(R/R_0)/d\varepsilon$, corresponding to the maximum rate of damage accumulation, and the strain $\varepsilon_{peak}$ at which this peak occurs. Both quantities, as well as crack onset strain, are given in Table \ref{tab:interface_parameters} for all interlayer systems.

Normalized resistance curves (Figure \ref{fig:res}) reveal distinct differences in damage onset and progression across the interlayer series. The 0 nm system shows the earliest deviation from the theoretical prediction, with COS and EFS values of 1.7 and 2\%, respectively, followed by the steepest resistance increase of all tested systems ($R/R_{0, max}$ = 55, not shown), almost an order of magnitude higher than for the other samples. This sample also has the highest instantaneous gauge factor and lowest strain at which this peak occurs ($d(R/R_0)/d\varepsilon$ = 265 and $\varepsilon_{peak}$ = 3.5\%). The 1 and 25 nm IL systems show intermediate COS (2.2 and 2.8\%) and EFS values (3\textendash 5\%) and resistance increase rates. These systems reach a lower maximum instantaneous gauge factor at a later strain (27 and 23, respectively, both at 8\% strain). Lastly, Al films with 0.14, 5, and 10 nm interlayers show self-similar resistance curves with increased COS and EFS (4-9 and 9-12\%) and lower $R/R_{0, max}$. The maximum instantaneous gauge factor, between 10 and 12 for these samples, is reached at 12\% strain. The 10 nm IL sample has a lower COS than the other samples in this group, but manages to conserve conductivity for as long a strain as the other ductile samples. 

\section{Discussion}

Combined structural and chemical characterization shows that increasing ALD thickness produces qualitatively distinct adhesion zones influenced by the interface architecture, which are reflected in the adhesion energies and crack morphologies of the respective systems. To link interface structure and mechanical response, the characteristic structural, chemical, and mechanical parameters of all interlayer systems are summarized in Table \ref{tab:interface_parameters}, which serves as the basis for the discussion below.

\begin{table}[htbp]
\centering
\caption{System metrics for different ALD interlayer (IL) thicknesses. The interfacial shear strength is abbreviated as $\tau_{IFSS}$. Calculated crack length $l_0$ and $\sigma_{max}$ are taken from \cite{byloff_mechanics_nodate}. $d(R/R_0)/d\varepsilon$ denotes the maximum instantaneous gauge factor, while $\varepsilon_{peak}$ denotes the strain at the maximum instantaneous gauge factor.}
\label{tab:interface_parameters}
\small 
\setlength{\tabcolsep}{2pt} 
\begin{tabular}{lcccccc}
\hline
\textbf{ALD IL thickness} & \textbf{0 nm} & \textbf{0.14 nm} & \textbf{1 nm} & \textbf{5 nm} & \textbf{10 nm} & \textbf{25 nm} \\
\hline
Adhesion energy \textit{$\Gamma$} [J/m$^2$] & 13.4 ± 3.1 & - & 18.4 ± 3.1 & - & 36.7 ± 3.3 & 32.9 ± 3.5 \\
\hline
Crack spacing $\lambda_{sat}$ [$\mu$m] & 4.41 ± 1.42 & 3.83 ± 0.69 & 4.52 ± 1.29 & 3.52 ± 1.32 & 3.08 ± 1.18 & 3.69 ± 1.25 \\
\hline
$\sigma_{max}$ [MPa]\cite{byloff_mechanics_nodate} & 562 ± 42 & 594 ± 27 & 660 ± 23 & 588 ± 20 & 522 ± 28 & 475 ± 10 \\
\hline
$\tau_{IFSS}$ [MPa] & 42 ± 14 & 54 ± 29 & 47 ± 14 & 57 ± 21 & 61 ± 18 & 43 ± 15 \\
\hline
Crack length $l_0$ [$\mu$m]\cite{byloff_mechanics_nodate} & 28.1--54.9 & 2.0--5.1 & 8.7--15.6 & 1.7--5.8 & 1.5--3.3 & 4.9--10.0 \\
\hline
Crack onset strain COS [$\%$] & 1.66 & 8.72 & 2.21 & 7.46 & 4.15 & 2.82 \\
\hline
$d(R/R_0)/d\varepsilon$ [-] & 265 & 11 & 27 & 12 & 10 & 23 \\
\hline 
$\varepsilon_{peak}$ [\%] & 3.5 & 12 & 8 & 12 & 12 & 8 \\
\end{tabular}
\end{table}

\subsection{Competing mechanisms and model for interface formation}
The 0 nm ALD reference sample (see Figure \ref{fig:tem-images-thin} A) exhibits an intermixed region whose thickness measured from HR-TEM (see Table \ref{tab:IL_thickness}) is consistent with previous literature examining Al-polyimide systems \cite{atanasoska_xps_1990, putz_combined_2017, putz_electromechanical_2022}. In the EDS profile, this intermixed region (green region in Figure \ref{fig:tem-images-thin} A iii) is evident from an increase in the C peak. However, even when taking into account sample tilt and beam spreading effects \cite{gauvin_universal_2016}, an oxidized region above the intermixed region remains (Figure \ref{fig:tem-images-thin} A iii, gray region). This can be explained by the gettering effect of Al, which absorbs residual oxygen and forms an Al$_2$O$_3$ layer \cite{vasile_aluminum_1989}. Residual O within the polyimide film may reflect incomplete removal of adsorbed surface species prior to deposition, including contributions from substrate cleaning and ambient exposure. This oxidized region, combined with the Al-O-C interface, could be the reason for low adhesion energy and brittle cracking compared to literature references (see Table \ref{tab:interface_parameters}). Additionally, previous literature that confirmed an adhesion-promoting Al-O-C interlayer involved a thermal component, such as polyimide spin-coated onto Al and subsequently cured \cite{oh_dislocation_2011}. As our depositions were done at room temperature, this thermal component is absent in our study. 

At the ultra-thin ALD regime of 0.14 nm (1 cycle), it is hypothesized that one ALD cycle provides additional functional -OH groups at the polymer surface. The expected ALD surface coverage on polyimide is 30-40\% at ultra-low cycle numbers \cite{ferguson_atomic_2004, astoreca_investigating_2021}. The additional functional groups introduced by one ALD cycle are nevertheless expected to facilitate Al-O-C complex formation \cite{atanasoska_xps_1990, atanasoska_aluminumpolyimide_1987} during subsequent Al sputtering. The thickness of the resulting layer is similar to the native IL measured by HR-TEM (see Table \ref{tab:IL_thickness}). However, the peak in the EDS profile is narrower and shows a clear Al plateau (Figure \ref{fig:tem-images-thin} B iii), while the oxidized region is smaller, pointing to a more coherent and defined layer. In the reference sample, the oxidized region was attributed to the gettering of residual oxygen by the sputtered Al \cite{vasile_aluminum_1989}. In the 1-cycle sample, the highly reactive TMA precursor is likely to consume part of this residual oxygen and adsorbed species at the polyimide surface already during the ALD half-cycle, converting it into a controlled Al-O(H) termination rather than leaving it available to the subsequently arriving Al. It is therefore hypothesized that a single ALD cycle suppresses uncontrolled residual oxidation of the sputtered Al, both by pre-emptively binding residual oxygen and by passivating the most reactive surface sites with -OH groups.

\begin{figure*}
    \centering
    \includegraphics[width=\linewidth]{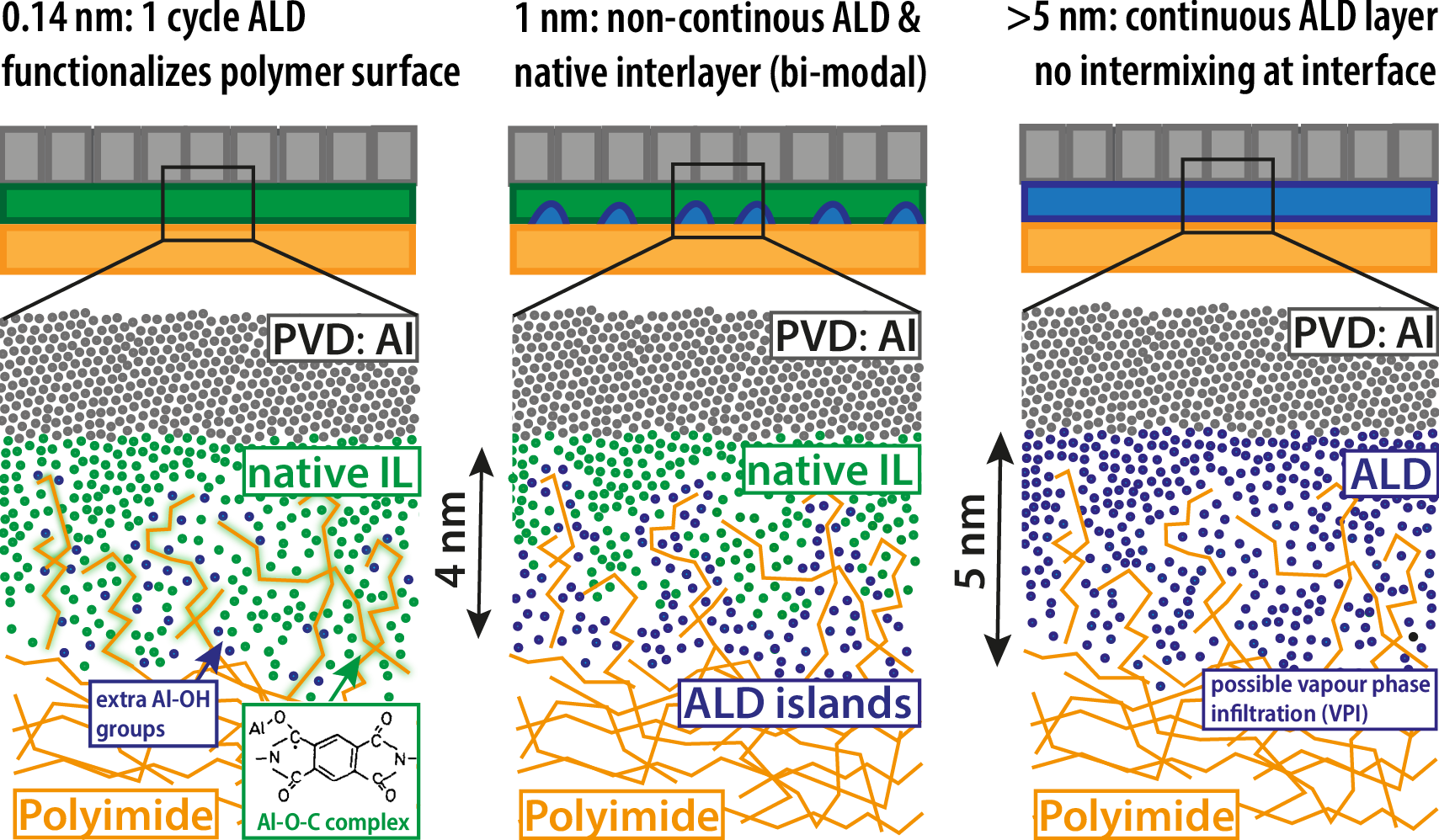}
    \caption{Interface formation model for increasing ALD interlayer thickness. Native interlayer formation is enhanced by Al-OH groups in the 1-cycle ALD system but impeded by ALD island formation at 1 nm (7 cycles). Above 5 nm, a continuous ALD layer blocks native interface formation.}
    \label{fig:ALD_model}
\end{figure*}

As the ALD interlayer thickness increases to 1 nm (7 cycles), the interface formation process becomes more complex. On polymer substrates, the ALD process follows an island growth mode \cite{puurunen_island_2004, puurunen_growth_2003} until coalescence, resulting in a uniform and dense ALD layer with full surface coverage. For thermal Al$_2$O$_3$-ALD \cite{astoreca_investigating_2021} coalescence is reached around 20 cycles, equivalent to 2.4 nm ALD thickness (2.8 nm at the GPC of 0.14 nm in this work). At lower deposition temperatures, higher cycle numbers are required before full layer coverage \cite{chang_investigation_2015, groner_low-temperature_2004, ferguson_atomic_2004}. At 1 nm (7 cycles), ALD island growth instead of full layer coverage is expected \cite{puurunen_island_2004, puurunen_growth_2003}. Unlike in the 0.14 nm ALD system, the ALD island growth in the 1 nm system is hypothesized to locally shield the polyimide surface from intermixing reactions with Al atoms occurring between islands, creating a heterogeneous interface. Correlative HR-(S)TEM, STEM-EDS, EELS and APT analyses reveal that the interaction zone of the 1 nm ALD system is indeed stabilized by a two-phase mixture of AlO$_x$H$_y$ — appearing in the form of discrete islands — and native Al-O-C intermixing. A further increase of the ALD interlayer thickness promotes the stabilization of the AlO$_x$H$_y$ phase, which develops into a continuous, stable wetting layer between Al and polyimide. The different processes taking place at the metal-polymer interface up to an ALD thickness of 5 nm are schematically summarized in Figure \ref{fig:ALD_model} in the form of a proposed interface formation model. 

To our knowledge, atom probe tomography of the 1 nm ALD structure represents the first APT study of a metal–polyimide interface; prior work has addressed bulk nanocomposite polymers \cite{douglas_3d_2026} and established specimen preparation methodology for thin polymer films on Al carriers \cite{prosa_atom_2010}. APT analysis of the 1 nm ALD interface reveals spatially heterogeneous O and C concentrations throughout the tip. Two chemically distinct regions are identified (cylinders in Figure \ref{fig:APT}D): one of high O and low C content, consistent with ALD-deposited AlO$_x$H$_y$ islands, and one of low O and high C content, attributable to the native Al–O–C interfacial layer formed by Al bonding to the polymer backbone \cite{atanasoska_xps_1990}, in which no oxygen beyond that of the substrate is expected. A proxigram analysis of an isolated high-oxygen region (Figure \ref{fig:APT}F) confirms co-enrichment of O and Al with concomitant C depletion, consistent with a discrete oxide island. The measured oxygen content agrees well with that reported for ALD interlayers in nanolaminated Al–AlO$_x$H$_y$ systems \cite{jansen_nanolaminated_2026}, further supporting the ALD island growth hypothesis. Using an analytical model for island growth \cite{szmyt_analytical_2026} with boundary conditions of zero and full (99-99.9\%) surface coverage $\Theta$ at 0 and 35 cycles, respectively, ranges for the nucleation site density and spacing between nucleation sites were estimated as $6\times10^{12}-9\times10^{12}cm^{-2}$ and 3.3 \textendash 4.1 nm. The inter-island spacing measured from our APT and EELS datasets aligns with this prediction. The absolute island count at 7 cycles is nonetheless below the model expectation, which we attribute to two processes well documented for ALD on polymers: island ripening, where adjacent nuclei coalesce into larger islands — supported by one $\sim$6 nm-wide island in our APT dataset — and nucleation delay, in which spontaneous nucleation continues at polyimide functional sites well into the early growth regime, rapidly saturating surface coverage once underway \cite{astoreca_investigating_2021}. The expected surface coverage from 0 to 35 cycles is given in Figure S1 in the supporting information.

When transitioning to thicker interlayers ($\geq$ 5 nm/35 cycles), a qualitative transformation in interface formation becomes evident. ALD now results in a continuous layer with complete surface coverage and stable growth per cycle \cite{puurunen_growth_2003, minton_protecting_nodate} (both studies from 2.5 nm/25 cycles, for thermal ALD). Beyond and including 5 nm ALD, the measured interlayer thicknesses values (see Table~\ref{tab:IL_thickness}) align with GPC predictions, indicating that additional native interfacial intermixing no longer occurs. The result is a homogeneous interface without the heterogeneity of the 1 nm system or the processing variability of the native interface.

It is hypothesized that a negligible amount of VPI, i.e. ALD growth below the polymer surface, takes place for all ALD IL systems prior to ALD coalescence. The potential VPI zone is identified in EDS line profiles as the transition region below the AlO$_x$H$_y$-polymer interface (Figure \ref{fig:tem-images-thick} iii) and marked with dashed blue/white areas. The depth is constant with increasing IL thickness/ALD cycle number. This is consistent with the fact that once the ALD layer has fully coalesced, no more infiltration can take place. Geometric projection alone produces a 5 nm transition region in all samples (Figure \ref{fig:tem-images-thick} D, E, F iii), which may mask any VPI contribution. We emphasize that 'negligible' here refers to the lateral extent of VPI in our STEM-EDS profiles relative to the resolution-broadened transition region ($\sim$5 nm). Note that EELS shows distinct AlO$_x$H$_y$ islands below the bulk Al interfacial region, indicating possible sub-surface VPI and ALD island growth. Even shallow sub-surface infiltration on this length scale may nonetheless contribute to interfacial mechanical coupling, as suggested by the cohesive sub-surface failure observed in cross-sectional TEM of buckles (Figure \ref{fig:TEM_delamination} ii\textendash v); we therefore treat VPI as a small but mechanically non-trivial contribution rather than as truly absent. 

Previous work has demonstrated that low-temperature alumina deposition like ours exhibits higher VPI rates compared to deposition within the conventional ALD temperature window at 120°C \cite{sun_influence_2013}. Still, the depth of our possible VPI zone (sub-5 nm) is shallow compared to literature on different polymers, reporting extensive sub-surface hybrid layer growth up to 120 nm (100 ALD cycles at 60 °C, on polyamide PA6) \cite{sun_influence_2013}. VPI depth strongly depends on polymer chemistry \cite{guo_recent_2017, azpitarte_scip_2020, spagnola_surface_2010}. For polymers with functional groups (e.g. C=O ester), TMA acts as a strong Lewis acid \cite{guo_recent_2017} and reacts at the functional group location. As polyimide has 4 carbonyl groups and one ether group as part of the polymer chain, it is expected that TMA preferentially reacts with the carbonyl group, which is a stronger Lewis base \cite{ronnby_surface_2023}. This would limit sub-surface diffusion somewhat, as polymer chains are not broken and the structure stays intact. For polyimide, vapour-phase infiltration has only been reported in ALD processes with changed parameters (e.g., higher TMA pulse time) to purposely infiltrate the polyimide layer \cite{niemiec_failure_2025}. 

\subsection{Interfacial shear strength}
The interfacial shear strength $\tau_{IFSS}$ quantifies the load transfer capacity between film and substrate \cite{agrawal_measurement_1989} and is calculated for each interlayer thickness by extracting the average saturation spacing of through-thickness cracks from the crack pattern (Equation \ref{interfacialSS}). Unlike the TID-derived adhesion energy $\Gamma$, which requires resolvable triangular buckles and is therefore undefined for the 0.14 and 5 nm systems, $\tau_{IFSS}$ can be evaluated for the full thickness series — making it the more inclusive descriptor of interface quality in this work. Systems with large buckles and straight cracks (0, 1, and 25 nm) show lower $\tau_{IFSS}$ values, with the 0 nm and 25 nm systems exhibiting the weakest interface (see Table \ref{tab:interface_parameters}). In contrast, systems with small buckles and angled, rounded cracks (0.14, 5, and 10 nm) exhibit higher $\tau_{IFSS}$. The 5 and 10 nm systems exhibit the strongest interfaces, with shear strengths exceeding 50 MPa — a $\geq$35\% improvement over the Al-polyimide (no ALD) reference. The associated uncertainty is dominated by the difficulty of measuring saturation crack spacing in systems with irregular, branched crack networks; nonetheless, the brittle-ductile distinction is preserved. 

The trend in $\tau_{IFSS}$ is consistent with the established mechanical picture in which improved adhesion enables a metal film to co-deform plastically with its substrate, producing shorter and more angled cracks rather than long mode-I fractures \cite{li_delocalizing_2005}. The correlation between higher $\tau_{IFSS}$ and the angled cracking visible in the 0.14, 5, and 10 nm systems (Figure \ref{fig:AFM}) therefore supports interpreting buckle morphology and crack geometry as proxies for interfacial load transfer. 

\subsection{Crack morphology and adhesion correlation}

The crack morphologies after uniaxial tensile loading, reported previously \cite{byloff_mechanics_nodate}, can be traced to the interlayer structure and chemistry described above, since the Al grain size is constant across the series \cite{byloff_mechanics_nodate}. Where the interface is compromised or heterogeneous, strain localizes \cite{oh_dislocation_2011} and long, straight through-thickness mode-I cracks form. This applies to the missing ALD step (0 nm), where residual oxygen and the absence of thermal activation hinder Al–O–C formation, and to the discrete oxide islands (1 nm), whose boundaries act as stress concentrators. The same crack type appears where the oxide itself embrittles (25 nm). In contrast, the enhanced –OH availability after a single ALD cycle (0.14 nm) and the fully coalesced 5 and 10 nm interlayers transfer interfacial shear uniformly, enabling plastic co-deformation with the substrate and producing short, angled cracks. The 10 nm system already shows the onset of embrittlement.

This crack morphology in turn governs the buckling and delamination response. As Frank et al. showed for brittle films on polyimide \cite{frank_relationship_2009}, tensile stress relaxation at crack flanks induces a transverse compressive stress through the lateral contraction mismatch between the fragmented film and the continuous substrate. Its magnitude scales with the degree of tensile relaxation, and hence with crack density and morphology. The long, through-thickness cracks in the 0, 1 and 25 nm systems relax tensile stress most efficiently and drive pronounced buckling. In the ductile systems (0.14, 5, 10 nm), the short, partial-depth cracks limit relaxation. The intact Al ligament beneath each crack and the bonded material flanking it keep carrying tensile load. The resulting transverse compression is smaller, consistent with the smaller, rounder buckles observed.

Where $\Gamma$ can be determined, the calculated adhesion energies (Table \ref{tab:interface_parameters}) increase with interlayer thickness, while the non-monotonic trend appears in crack morphology and $\tau_{IFSS}$. The 0 nm reference system is comparable to literature \cite{putz_interfacial_2018} (13.4 ± 3.1 $J/m^2$ vs. 12 ± 3 $J/m^2$), while all ALD interlayer systems where adhesion energy could be calculated show higher values. The adhesion energy of the 1 nm IL system (18.4 ± 3.1 $J/m^2$) is the most comparable to the 0 nm reference system, strengthening the hypothesis that the bimodal island-growth interface introduces stress concentrations at the interface that offset any AlO$_x$H$_y$ bonding advantage. In the 0.14 and 5 nm IL systems, the transverse features are round and small, and thus lie outside the geometric assumptions of the TID model \cite{cordill_ductile_2014}. 

Only for 10 nm within the ductile series, having transitional buckle geometry, can $\Gamma$ be quantified. We note that the adhesion energy value ($\Gamma_{10nm}$ = 36.7 ± 3.3 $J/m^2$) reported here is the highest across the IL thickness series and represents a lower bound on the true interfacial adhesion energy, as the elasto-plastic substrate deformation visible beneath the 10 nm system's buckles (Figure \ref{fig:TEM_delamination} A i) dissipates energy that the TID model does not account for. The true adhesion energy of this interface is therefore plausibly higher than the value extracted from buckle geometry alone. In systems where the thin film has good adhesion to the polymer substrate, it is possible that both components deform plastically together with the film \cite{pan_nonlinear_2014}. This mechanism may account for the highest adhesion energy observed in this system. At higher IL thicknesses (25 nm IL system), the adhesive benefit of the ALD interlayer is still relevant, but is offset by the effect of oxide embrittlement \cite{byloff_mechanics_nodate}. 

\subsection{Buckle geometry as a diagnostic for interface quality}

\begin{figure}
    \centering
    \includegraphics[width=\linewidth]{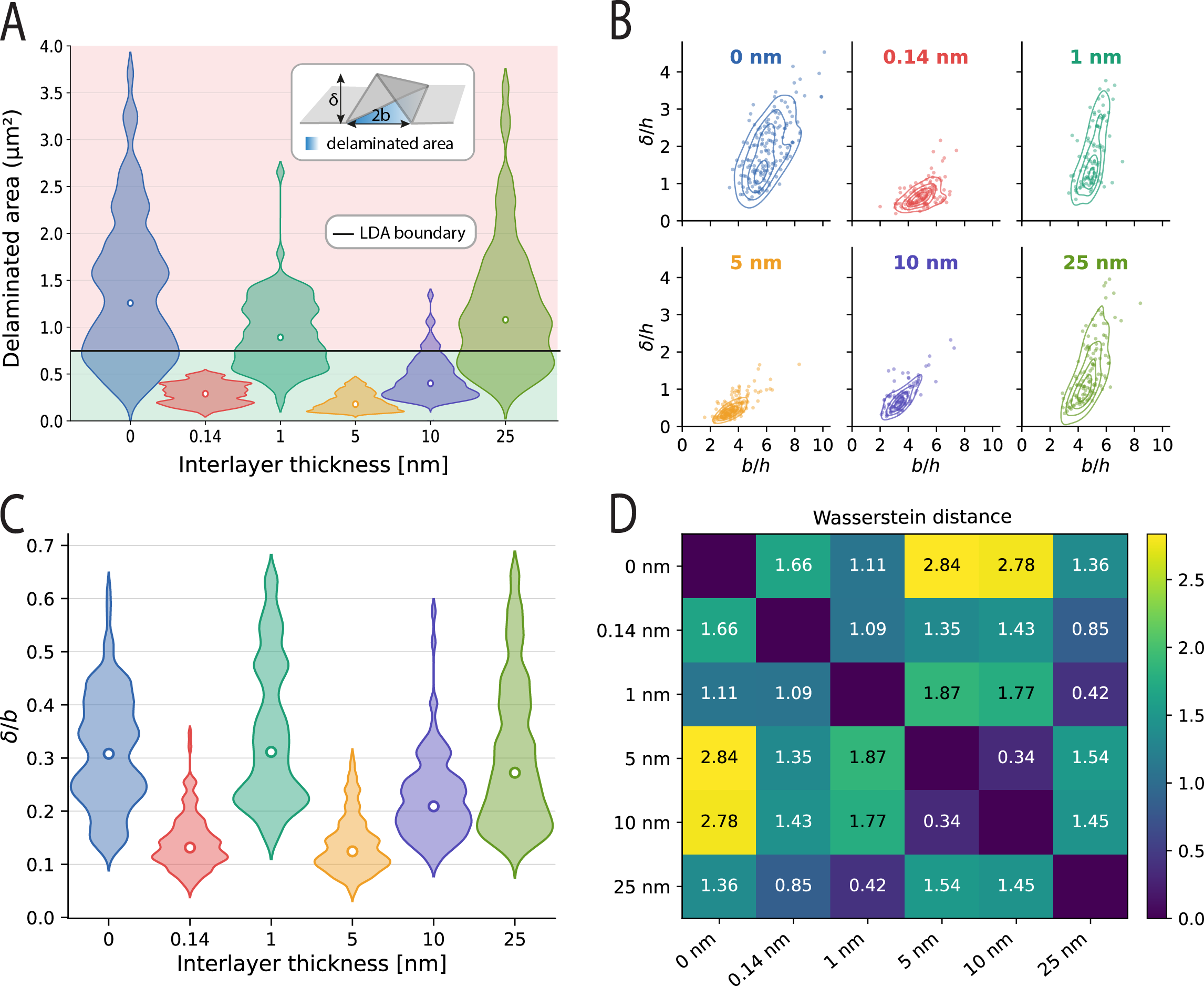}
    \caption{Buckle area and geometry analysis for all interlayer systems. A: Violin plots of delaminated buckles. A linear discriminant analysis (LDA) boundary (black line) separates brittle and ductile regime, marked in red and green, respectively. B: kernel density estimation (KDE) plots comparing height and width of buckles (normalized by film thickness h) between all interlayer systems. C: violin plots comparing aspect ratios of all interlayer systems. D: 2D Wasserstein distance matrix quantifying differences between buckle distributions of each interlayer system.}
    \label{fig:Buckle_geometry}
\end{figure}

The TID model used above to extract $\Gamma$ relies on the geometric assumption of buckles with a well-defined triangular footprint and sufficient out-of-plane deflection. In our ductile systems (0.14 and 5 nm), buckles are predominantly small and round, falling outside these geometric requirements, and $\Gamma$ is consequently undefined. This is not a limitation of the systems but of the descriptor: the very absence of large, well-formed buckles in these conditions is itself a signature of strong interfacial coupling. To resolve adhesion quality across the full thickness series — including conditions where conventional adhesion energy cannot be evaluated — we introduce buckle geometry statistics as a complementary, distribution-based descriptor. The objective is twofold: to test whether buckle morphology independently distinguishes the brittle and ductile groups established above from electromechanical and crack-pattern data, and to provide a transferable diagnostic that does not require TID-compatible geometry. To this end, an analysis of buckle area and geometry for all interlayer systems is shown in Figure \ref{fig:Buckle_geometry}.

Where $\delta/h$ characterizes the shape of individual buckles and thus the local failure mode, the total delaminated area per buckle captures the extent to which the interfacial driving force propagates laterally, providing an indicator of failure mode. A statistical comparison between ductile (0.14, 5, 10 nm) and brittle (0, 1, 25 nm) interlayer systems reveals a highly significant difference in delaminated buckle area, with a Mann-Whitney p-value of $3.1 × 10^{-70}$ and a permutation p-value below the resolution of 10 000 shuffles. The ductile group median (0.29 $\mu m^2$) is approximately 3.5-fold lower than that of the brittle group (1.03 $\mu m^2$), consistent with ductile interlayers dissipating elastic strain energy at the interface and thereby arresting lateral buckle growth. Linear discriminant analysis (LDA) locates the optimal decision boundary at 0.75 $\mu m^2$, with a cross-validated classification accuracy of 83.2\% ± 3.1\%. The remaining $\sim$17\% misclassification rate reflects distributional overlap near the boundary and is physically plausible: the 10 nm ductile system exhibits a transitional character, with a distribution spanning both sides of the 0.75 $\mu m^2$ threshold. Notably, the 10 nm system was the only ductile condition for which adhesion energy could be determined, consistent with a ductile-to-brittle transition at this interlayer thickness.

Visually, kernel density estimation (KDE) plots (Figure \ref{fig:Buckle_geometry} B) show a clear distinction between samples with brittle (0, 1, and 25 nm) and ductile deformation behavior (0.14, 5, and 10 nm), where especially in ductile interlayer samples the buckle height $\delta$ is lower. Violin plots (Figure \ref{fig:Buckle_geometry}) comparing aspect ratios of buckle geometry confirm this hypothesis, showing distinctly lower aspect ratios for the 0.14 and 5 nm systems, with the 10 nm system being a transitional case. A pairwise 2D Wasserstein distance matrix \cite{villani_topics_1973} was computed between KDEs of the joint ($\delta/h$, $b/h$) empirical distributions across all six conditions (Fig. \ref{fig:Buckle_geometry}), quantifying their (dis)similarity. Larger matrix entries indicate greater divergence between distributions. The 0 nm reference film system is the most dissimilar to the ductile (0.14, 5, and 10 nm) systems, with buckles being both significantly broader and higher. The 5 and 10 nm as well as the 1 and 25 nm systems are very similar (W = 0.34, 0.42, respectively), indicating self-similar ductile and brittle regimes. 

While the 2D Wasserstein matrix captures overall distributional (dis)similarity in the joint ($\delta/h$, $b/h$) space, $\delta/h$ alone shows the clearest marginal separation between the two groups and has direct fracture-mechanical motivation as the normalized out-of-plane deflection governing the buckling driving force \cite{hutchinson_mixed_1991}. The remainder of the analysis, therefore, focuses on $\delta/h$ as the primary geometric descriptor of failure mode. To assess whether the buckle geometry independently supports the brittle/ductile distinction previously derived from crack pattern analysis \cite{byloff_mechanics_nodate}, a permutation test was performed on the proposed grouping (brittle: 0, 1, 25 nm; ductile: 0.14, 5, 10 nm). The test statistic was the ratio of mean within-group to mean between-group Wasserstein distance \cite{villani_topics_1973} computed on the $\delta/h$ distributions. A ratio below unity indicates that the proposed groups are more compact in distribution space than the global spread. The observed ratio (0.22) was compared against a null distribution generated from 10,000 random permutations of the group labels. Classifying buckles by fragmentation mode (brittle vs. ductile) yielded significantly tighter within-group distributions of $\delta/h$ than random partitioning of the dataset (p = 0.02), demonstrating that normalized buckle amplitude is a geometric signature of the failure mode independent of the classification criteria.

Brittle failure is associated with through-thickness crack propagation in the film transverse to the loading direction (mode I), where transverse residual stress subsequently drives out-of-plane buckling \cite{hutchinson_mixed_1991}. Ductile failure produces angled crack trajectories with a significant mode II component, reducing the effective transverse stress available to drive buckling deflection. Consequently, ductile conditions exhibit systematically lower $\delta/h$, reflecting the reduced transverse loading imposed by the angled crack geometry. The distribution of $\delta/h$ therefore serves as a geometric descriptor of the failure mode, consistent with the brittle/ductile classification established independently by interfacial shear strength and electro-mechanical properties (COS, EFS, $d(R/R_0)/d\varepsilon$, and $\varepsilon_{peak}$).

Cross-sectional TEM analysis of buckles in the 10 and 25 nm systems (Figure \ref{fig:TEM_delamination}) reveals that delamination propagates 10–20 nm into the polyimide substrate, indicating cohesive failure within the polymer for both brittle and ductile crack patterns. Cohesive substrate failure has been previously reported in ion-beam-modified metal-polymer systems \cite{ratchev_ion_1995}, where it was interpreted as evidence that the interface had been strengthened beyond the near-surface cohesive strength of the polymer. All measured $\tau_{IFSS}$ values are in the order of the shear strength of the polyimide itself, estimated as $\tau_{y}=\sigma_y/\sqrt{3}\simeq$40 MPa \cite{Zhang2012TensilePA, hill1950}, which is consistent with the cohesive failure. However, the measured adhesion metrics still reflect ALD interlayer-mediated interface quality, as both adhesion energies and interfacial shear strengths are not independent of interlayer thickness. The data show systematic, statistically significant variation in $\Gamma$, $\tau_{IFSS}$, and buckle geometry across the series. Additionally, the cohesive fracture depth (10–20 nm) is comparable to the interlayer thickness itself, so the stress field driving delamination remains shaped by the elastic mismatch at the metal-oxide-polymer boundary. 

Preferential failure next to the ALD-polymer interface is plausibly induced by strong ALD interlayer-polymer substrate bonding, possibly aided by a VPI contribution, which shifts stress concentrations into the near-surface polymer below. This mechanism, however, is similar for both the ductile (10 nm) and brittle (25 nm) interlayer samples, indicating that other processes such as dislocation storage or transmission at the interface facilitate the plasticity observed in the top Al layer for ductile systems. Such constraints on plasticity may be thickness-dependent: below a critical oxide volume, insufficient energy can be accumulated for shear band formation within the interlayer \cite{edwards_thinnest_2022,glushko_how_2024}, suppressing this deformation mode. With interfacial shear inhibited, grain sliding and rotation are not readily accommodated, and dislocations are instead stored within the Al film — reinforcing the interface and enhancing apparent adhesion. The ductile behavior of the 5 and 10 nm interlayer systems thus reflects two mutually reinforcing effects: a crack population biased toward angled, partial-depth cracking, and suppressed interfacial shear, quantified by a higher interfacial shear strength $\tau_{IFSS}$, confining plasticity to the Al film. Both contributions are eventually offset through embrittlement of the oxide: at larger interlayer thicknesses, shear bands can develop within the interlayer, relieving this constraint and weakening the system overall.

\subsection{Breaking the adhesion-ductility tradeoff: design rules and outlook}

\begin{figure*}
    \centering
    \includegraphics[width=\linewidth]{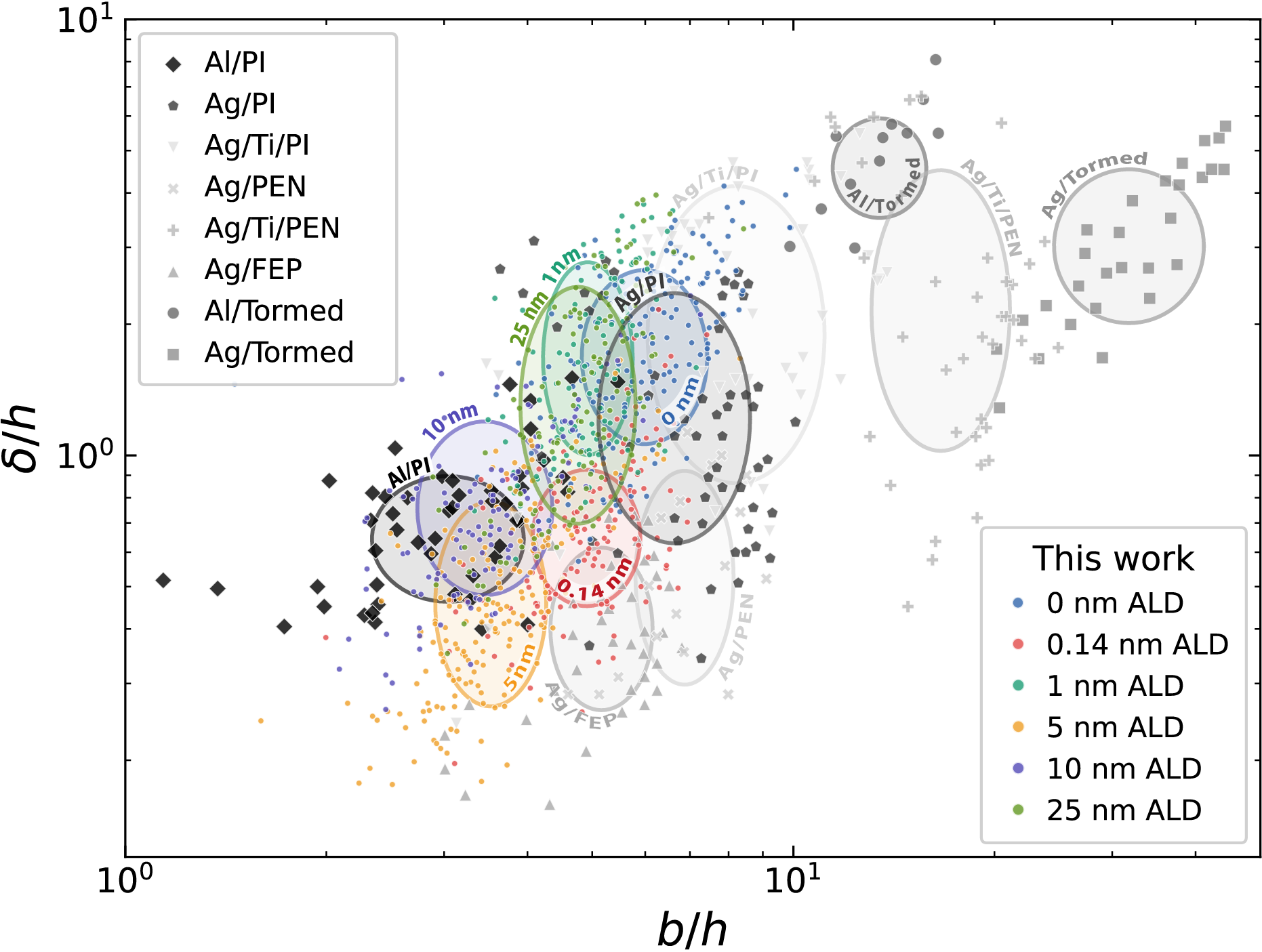}
    \caption{Comparison of buckle geometry to literature data \cite{cordill_influence_2022, putz_mechanical_2020, cordill_annealing_2023}. Literature data is given in shades of grey, while data presented in this work is given in a color code consistent with Figure \ref{fig:Buckle_geometry}. Shaded ellipses bound the area of the 16th–84th percentile (± 1$\sigma$ in log space) for each distribution.}
    \label{fig:geometry_comparison}
\end{figure*}

To assess whether adhesion improvements in the interlayer thickness series are significant, buckle geometry statistics were compared to literature data in Figure \ref{fig:geometry_comparison}\cite{cordill_influence_2022, putz_mechanical_2020, cordill_annealing_2023}. Ductile ALD IL systems (0.14, 5, and 10 nm) cluster at the lowest $\delta/h$ and $b/h$; the 5 nm system outperforms even the optimally processed Al/PI reported previously \cite{putz_influence_2017}. Unlike metallic adhesive interlayers (Ag/Ti/PI, Ag/Ti/PEN), which enlarge delaminations relative to their interlayer-free counterparts \cite{cordill_influence_2022}, optimized ALD systems produce smaller buckles than any conventional system in the comparison, indicating that the ALD interlayer approach suppresses delamination rather than promoting it.

The existence of an optimal interlayer thickness window (5–10 nm) reflects two competing physical constraints. The lower bound near 3 nm corresponds to the ALD coalescence threshold on polyimide: below this thickness, island growth yields heterogeneous interfaces with locally uncovered substrate (Figure~\ref{fig:ALD_model}), and adhesion degrades accordingly compared to the optimal system. This threshold is substrate-dependent and could, in principle, be shifted by increasing nucleation site density \cite{vasile_aluminum_1989, collaud_surface_1993}. The upper bound is not related to adhesion energy, but rather set by the intrinsic ductile-to-brittle transition of the ALD-oxide and thickness ratio of the brittle to ductile phase \cite{byloff_mechanics_nodate}. While the 5–10 nm window identified here is system-specific, the bounding principles, namely the coalescence threshold below and the oxide ductile-to-brittle transition above, constitute a transferable framework for interlayer design in flexible thin-film systems.

The competing mechanisms identified here govern interlayer performance through three distinct contributions: surface functionalization enhances native interlayer formation, ALD island coalescence sets the lower thickness bound, and oxide embrittlement sets the upper bound. These mechanisms should operate in any metal/ALD-oxide/polymer system with suitable surface chemistry for ALD nucleation, with the optimal window estimable from known nucleation behavior and oxide mechanical properties. Beyond the specific Al/IL/PI system studied, the methodological framework is likewise transferable: correlative EELS and APT-based interface analysis, Wasserstein-distance buckle classification, and interfacial shear strength each address generic challenges in hetero-interface characterization. 

ALD addresses key limitations of the three established adhesion strategies. Where plasma pre-treatment risks polymer chain fragmentation and time-dependent adhesion loss \cite{mozetic_aging_2023, ciobanu_adhesion_2024}, ALD is a mild, self-limiting process compatible with sensitive polymers, making functional groups more available for further processing \cite{collaud_surface_1993}. Where metallic adhesion-promoting interlayers improve bonding at the cost of embrittling the overlying ductile film, the 5–10 nm ALD window strengthens the interface while enhancing plastic co-deformation. Finally, where native intermixing is sensitive to deposition conditions, substrate cleanliness, and thermal history, ALD provides controlled, reproducible interlayer formation, with a single cycle additionally capable of compensating for compromised native intermixing under non-ideal deposition conditions. ALD furthermore remains scalable and compatible with roll-to-roll manufacturing via spatial atmospheric ALD \cite{illiberi_spatial_2013}.

\section{Conclusion}
This study establishes a mechanistic framework for understanding how atomic layer deposited (ALD) AlO$_x$H$_y$ interlayers govern the adhesive properties of Al thin films on polyimide substrates. By systematically varying the interlayer thickness from 0.14 to 25 nm and correlating nanoscale interface structure with macroscale adhesion and crack morphology, we identify four distinct interfacial regimes arising from competing interface formation pathways:
\begin{enumerate}
\item \textbf{0 nm reference.} Without ALD, native Al–O–C intermixing forms by spontaneous reaction between sputter-deposited Al and the polyimide substrate. Under our room-temperature, non-UHV deposition conditions, this native interlayer is accompanied by a residual oxidized region, and the resulting interface promotes long, through-thickness mode-I cracking and the earliest electromechanical failure of the series (COS = 1.7\%).
\item \textbf{0.14 nm.} A single ALD cycle functionalizes the polymer surface with –OH groups, enhancing native Al–O–C complex formation during subsequent Al sputtering. The resulting interface
exhibits a sharper compositional gradient and a more spatially confined intermixing region, with the interlayer more clearly delineated from the substrate. This results in delayed crack onset, short angled cracks, and ductile co-deformation with the substrate.
\item \textbf{Sub-coalescence ALD.}  Incomplete ALD coalescence produces a bimodal interface in which discrete AlO$_x$H$_y$ islands coexist with native intermixing between them — resolved here for the first time by correlative electron energy loss spectroscopy and atom probe tomography. The islands locally shield the polymer from intermixing reactions and introduce stress concentrations at island boundaries, resulting in brittle, through-thickness cracking despite the  AlO$_x$H$_y$ bonding contribution.
\item \textbf{Continuous ALD ($\geq$ 5 nm).} From 5 nm onward, a homogeneous, continuous ALD interlayer replaces native intermixing entirely. In the 5–10 nm window the oxide interlayer remains intrinsically ductile, yielding optimal adhesive and mechanical properties: interfacial shear strengths exceeding 50 MPa ($\geq$35\% improvement over the native interface) and conductivity maintained up to $\sim$9\% applied strain. The 10 nm system, the only ductile condition for which $\Gamma$ can be quantified, reaches 36.7 ± 3.3 $J/m^2$, 2.7 times the value of the 0 nm reference (13.4 ± 3.1 $J/m^2$). This value is a lower bound, as the TID model does not account for plastic substrate deformation. From $\geq$10 nm, the intrinsic ductile-to-brittle transition of the amorphous oxide dominates, inducing embrittlement through interlayer fracture.
\end{enumerate}

Cross-sectional TEM analysis of buckles reveals that for systems with continuous ALD interlayers, failure occurs cohesively 10-20 nm below the polymer surface. Statistical analysis of buckle geometry, quantified through 2D Wasserstein distances and benchmarked against literature data from diverse metal-polymer systems, confirms that the optimized ALD systems achieve a qualitatively distinct adhesion regime with smaller delamination features than any conventional system in the comparison.

The competing-pathways framework resolves the non-monotonic thickness dependence previously observed in electromechanical studies and identifies the bounding constraints of the optimal interlayer window: the ALD coalescence threshold ($\sim$3 nm on polyimide) sets the lower bound, and the substrate-proximity-shifted oxide ductile-to-brittle transition ($\geq$ 10 nm) sets the upper bound. Neither bound is set by interfacial strength alone. By achieving simultaneous improvements in adhesion and ductility, the ALD interlayer approach breaks the adhesion-ductility tradeoff inherent to conventional metallic adhesion-promoting interlayers while avoiding the polymer-damage risks of aggressive surface treatments, offering a scalable, mild alternative for engineering robust metal-polymer interfaces in flexible electronics and beyond.

\section{Experimental} \label{sec:Experimental}

\subsection{Synthesis of aluminum/interlayer/polyimide thin film systems} 
Al thin films (140 nm nominal thickness) were sputter-deposited (physical vapor deposition (PVD)) onto 50 $\mu$m-thick polyimide (PI-DuPont Kapton\textsuperscript{\textregistered} HN) substrates, both with and without amorphous(am)-AlO$_{x}$H$_{y}$ interlayers. The polymer substrates were pre-cut into a testing geometry (tensile strips of 5 x 0.6 cm) to avoid edge effects from post-deposition cutting. Substrates were ultrasonically cleaned in acetone and isopropanol (5 min each) prior to deposition. The depositions were done using a combined ALD-PVD setup (SwissCluster SC-1, for a schematic see \cite{byloff_atomic_2025}), using two equidistant planar Al targets (diameter 50.8 mm, purity 99.999\%, HMW Hauner GmbH) without substrate rotation. ALD of the interlayers was performed at room temperature (RT) using a precursor sequence with the following pulse-exposure-purge: (i) Al(CH$_3$)$_3$ (TMA, Dockweiler Chemicals GmbH), 0.2-0.5-20 s and (ii) H$_2$O, 0.15-1-20 s for 0, 1, 7, 35, 70, and 175 cycles; nominal thicknesses 0, 0.14, 1, 5, 10, and 25 nm. The deposition resulted in an am-AlO$_{x}$H$_{y}$ layer with a growth per cycle (GPC) of 0.14 nm, which is comparable to values reported in literature for RT alumina ALD \cite{valdesueiro_gas-phase_2015}. The stoichiometry of the ALD layer on a polyimide substrate was ascertained using Rutherford backscattering and elastic recoil analysis (RBS/ERDA). Sputtering conditions for Al layers (summarized in Table S1 in the supporting information together with resulting layer thicknesses) include a current of 280 mA, a base pressure lower than 2.2 × 10$^{-6}$ mbar, a working pressure of 7\textendash10 × 10$^{-3}$ mbar and a combined deposition rate of 0.11\textendash0.16 nm/s. 

\subsection{Microstructural analysis: morphology, structure, chemical nature}
Transmission electron microscopy in parallel illumination (TEM) and conical illumination (STEM) operation modes was employed to perform morphological, analytical and phase analysis of the Al/interlayer/PI systems. (S)TEM specimens were prepared using a focused-ion beam technique (FIB, Tescan Lyra/XMU Dual beam FIB operated at 30 kV Ga$^+$-source potential: 240 pA for fast milling, 45 pA and lower for fine milling and polishing) \cite{giannuzzi_introduction_2005}. A C$_s$-corrected TSF Titan Themis 200 G3 (Thermofischer Scientific, USA) instrument operated at 200 kV acceleration voltage was used for high resolution (HR)-TEM and Energy Dispersive X-ray Spectroscopy (EDS) studies in the STEM spectrum imaging (SI) mode to analyze the morphology and atomic structure of ALD interlayer and Al layer. For EDS analysis, only frames acquired before visible electron beam-induced damage of the polymer substrate were selected (20-50 frames, 256 × 256 px$^2$ resolution, 10 $\mu$s dwell time), as prolonged exposure progressively broadened the interfacial signal. 

To complement the EDS SI studies, Electron Energy Loss Spectroscopy (EELS) was performed using a JEOL JEM-F200 (JEOL, Japan, at ScopeM (ETH Zürich)) operated at 200 kV acceleration voltage and equipped with a Gatan Imaging Filter (GIF) “Continuum”. The EELS SI studies were carried out in a dual EELS mode using the 2.5 mm spectrometer aperture, energy dispersions of 0.15 and 0.3 eV/channel, and a resolution of 1024 × 1024 px$^2$. The EEL spectra from the interface region  were acquired in a drift-corrected, high-quality mode using frame summing (100-200 frames) to improve the signal-to-noise ratio. 

For the Atom Probe Tomography (APT) study, site-specific specimens were prepared using a Thermo Fisher Scientific Helios 5 UX equipped with a Ga$^+$ ion source. To minimize the insulating polymer volume in the apex of the final APT tip, the bilayer stack was intentionally inverted during specimen preparation. A $\sim$3~µm thick Pt cap was deposited by electron- and ion-beam assisted deposition in a stepped (“staircase”) geometry to provide sufficient material to mount the inverted lift-out section onto the micropost. Following the standard lift-out procedure \cite{thompson_situ_2007}, a wedge-shaped section containing the Al/AlO$_x$H$_y$ interface was extracted, temporarily attached to a TEM grid finger, and subsequently attached to the Si micropost after 180° rotation. Before final sharpening, a coarse milling step removed most of the polymer ($\sim$500 nm remaining). The mounted section was then shaped into an APT tip by successive annular milling steps, further reducing the remaining polymer thickness to $<$100 nm near the apex while positioning the interface within the analysis region.

\subsection{Adhesion characterization} \label{sec:Adhesion_characterization}

To induce buckling, three samples of each interface structure were uniaxially strained to 40\% using a MTS Tytron 250 tensile testing machine with a quasi 4\textendash point probe resistance setup (Keithley 2000 multimeter) integrated into the grips. Five post\textendash mortem atomic force microscope (AFM) images (Cypher AFM, Asylum Research) per interlayer condition were used to determine saturation crack spacing, buckle geometry and delaminated area. For each interlayer condition, buckle geometry was extracted from 40 buckles and delaminated area from at least 80 buckles. Delamination was identified using secondary electron (SE, TFS Magellan 400, ScopeM, ETH Zurich) and TEM analysis after FIB cross\textendash sectioning (Tescan Lyra/XMU Dual beam FIB: 240 pA for rough cutting, 45 - 10 pA for polishing) and subsequent lift-out. To confirm the polymer delaminates together with the ALD interlayer, High-Angle Annular Dark-Field (HAADF) imaging in STEM imaging mode combined with EDS area mapping was used. From extracted AFM surface profiles, through\textendash thickness cracks, as opposed to necking, were classified as having a $\Delta$/h ratio $>$ 15\% ($\Delta$ being the penetration depth of the AFM tip and \textit{h} being the film thickness) \cite{cordill_fragmentation_2013}.

The adhesion energy was determined quantitatively using the tensile induced delamination (TID) model, in which the measured buckle geometry is fitted to extract the parameter $\alpha$ \cite{cordill_adhesion_2010}:

\begin{equation}
    \sqrt{\frac{\delta}{h}} = (2\alpha)^{\frac{1}{4}}\frac{b}{h}\left(1+\sqrt{1+\frac{3}{4}\alpha\frac{b}{h}^4}\right)^{-\frac{1}{4}}
\end{equation}

where $\alpha$ is directly related to the adhesion energy $\Gamma$ via: 

\begin{equation}
    \alpha = \frac{4\Gamma}{hE_f'}(\frac{2}{\pi})^4
\end{equation}

with $E_f'= E_f/(1-\nu_f^2)$ ($E_{f,Al}$  = 70 GPa, $E_f' = 7.95 \times 10^{10}$) as the modified Young's modulus to account for the Poisson effect, $\delta$ the height and \textit{b} the half width of the buckle, $\nu_f$ the Poisson ratio of the metal thin film ($\nu_{f, Al}$ = 0.33). For 5-25 nm ALD interlayer thickness, a parallel Voigt model was used to account for elastic constant mode mixity \cite{voigt_ueber_1889} ($\nu_{AlO_xH_y}$ = 0.24, $E_{AlO_xH_y}$ = 134 GPa). Buckle geometry measurements and fitted $\alpha$ curves and values are reported in Figure S2 in the supporting information. The TID model assumes buckles of well-defined triangular footprint with sufficient out-of-plane deflection; systems whose delamination features are predominantly round or too small to resolve reliably fall outside these geometric assumptions. For such systems, interfacial shear strength (Eq. \ref{interfacialSS}) and buckle geometry statistics serve as complementary measures of interface quality.

From the average saturation crack spacing $\lambda_{sat}$, the interfacial shear strength $\tau_{IFSS}$ was estimated for all systems using: 
\begin{equation}
    \tau_{IFSS} = \frac{3\pi}{4}\frac{h}{\lambda_{sat}}\sigma_{max}
\label{interfacialSS}
\end{equation}
\cite{agrawal_measurement_1989, jobin_rate_1992} with \textit{h} as the film thickness and $\sigma_{max}$ the maximum tensile strength. Maximum stress values obtained from in situ film stress measurements with X-ray diffraction were taken from our recent publication \cite{byloff_mechanics_nodate}. 

\subsection{Statistical analysis}
Non-parametric tests were employed throughout, as buckle geometry distributions ($\delta/h$ and $b/h$) are non-Gaussian with unequal sample sizes across interlayer conditions. 
\textbf{Global comparison.} A Kruskal-Wallis H-test \cite{kruskal_use_1952} was first applied to assess whether the six interlayer conditions differ significantly in their $\delta/h$ distributions.
\textbf{Pairwise comparisons.} Where the global test was significant, Mann-Whitney U tests (two-sided, two-group comparison) \cite{mann_test_1947} were conducted for all 15 condition pairs (i.e., all unique pairwise combinations of the six interlayer conditions). A ranked system was used due to the non-gaussian nature of the buckle geometry data. Since testing all 15 pairs multiplies the number of comparisons, the probability of at least one false positive arising by chance increases accordingly, and the raw p-values must be adjusted to account for this. To control the false discovery rate at $\alpha = 0.05$, p-values were corrected using the Benjamini-Hochberg (BH)\cite{benjamini_controlling_1995} procedure.
\textbf{Two-group permutation test.} To evaluate whether the proposed brittle/ductile grouping based on crack pattern and in-situ electrical resistance measurements (brittle: 0, 1, 25 nm; ductile: 0.14, 5, 10 nm) produces more internally consistent buckle geometry than expected by chance, a permutation test \cite{pesarin_permutation_2010} was performed on the $\delta/h$ distributions. The test statistic was the ratio of mean within-group to mean between-group first Wasserstein distance (earth mover's distance) \cite{bachmann_wasserstein_2023}, computed over all pairwise combinations within and between the two groups. As the Wasserstein distance compares full distributions rather than summary statistics, it is sensitive to outliers in the tails of the buckle geometry data. To assess significance, the six conditions were randomly reassigned into two groups of three, and the test statistic was recomputed for each of 10,000 such random partitions, building a null distribution of ratios expected under no meaningful grouping. The observed ratio was then compared against this distribution. If it falls below nearly all values in the null distribution, the physically motivated brittle/ductile grouping can be considered more internally consistent than a random assignment of conditions.
\textbf{Bivariate distributional comparison.} To quantify overall (dis)similarity between the joint ($\delta/h$ , $b/h$) distributions of all six conditions, pairwise 2D Wasserstein distances were computed using an entropy-regularized Sinkhorn approximation \cite{cuturi_sinkhorn_2013} of the optimal transport cost. Each condition's bivariate distribution was first estimated by Gaussian kernel density estimation (KDE), with Scott's rule used for automatic bandwidth selection \cite{scott_multivariate_2015}, and evaluated on a shared grid. The regularized transport cost (2D Wasserstein distance) between each pair of discretized distributions was then computed with regularization strength $\epsilon = 0.05 \times max(M)$, where M is the squared-Euclidean cost matrix, using 200 Sinkhorn iterations.
\textbf{Delaminated area classification.} The difference in delaminated buckle area between ductile and brittle groups was assessed using a two-sided Mann-Whitney U test and confirmed with a permutation test (10,000 shuffles). A linear discriminant analysis (LDA) \cite{fisher_use_1936} boundary was determined and its classification accuracy evaluated using 5-fold stratified cross-validation \cite{pedregosa_scikit-learn_2011}.

All statistical analyses were performed in Python 3 using SciPy (v1.17; kruskal, mannwhitneyu, wasserstein$\_$distance, gaussian$\_$kde) \cite{virtanen_scipy_2020}, NumPy \cite{harris_array_2020}, and scikit-learn (linear discriminant analysis, stratified cross-validation) \cite{pedregosa_scikit-learn_2011}; no external optimal transport libraries were used.

\begin{acknowledgement}
The authors thank Ralph Spolenak (Nanometallurgy, ETH Zurich) for general discussion and Zhongqi Ma (Nanometallurgy, ETH Zurich) for SEM analysis (Figure 3). We also appreciate the input of Wojciech Szmyt (EPFL) for discussion on the ALD surface coverage model. J. B. and B. P. acknowledge funding from the Swiss National Science Foundation under the Ambizione grant agreement No. PZ00P2\_202089. C.O.W.T. gratefully acknowledges the financial support under the scope of the UFO program (SPM \textendash PN 3022) by the Austrian State of Styria (Land Steiermark \textendash  Abteilung 12 Wirtschaft, Tourismus, Wissenschaft und Forschung). We thank HZB for the allocation of synchrotron radiation beamtime (231–11757–ST). The authors thank the KMC–II (Daniel Toebbens) beamline team as well as Megan Cordill for access to the laboratory and technical help during the uniaxial tensile straining experiments described in this paper.

\textbf{CRedIT authorship statement} 

J. Byloff: Conceptualization, Investigation, Visualization, Writing\textendash  Original Draft Preparation, Writing - Review \& Editing
\\
V. Devulapalli: Investigation, Writing\textendash  Review \& Editing
\\
S. A. Gerstl: Investigation, Methodology, Writing\textendash  Review \& Editing
\\
R. Jahnknecht: Investigation, Methodology, Writing\textendash  Review \& Editing
\\
C. Trost: Investigation, Methodology, Validation, Writing\textendash  Review \& Editing
\\ 
A. Sologubenko: Investigation, Writing\textendash  Review \& Editing
\\ 
B. Putz: Conceptualization, Funding Acquisition, Project Administration, Supervision, Writing\textendash  Review \& Editing

\end{acknowledgement}

\begin{suppinfo}

Supporting Information includes PVD deposition parameters of the top Al layer, a calculated ALD surface coverage plot, and adhesion energy calculations for the 0, 1, 10, and 25 nm interlayer systems. 

\end{suppinfo}

\bibliography{3_bibliography}

\end{document}


\renewcommand{\figurename}{Figure}
\renewcommand{\thefigure}{S\arabic{figure}}

\renewcommand{\tablename}{Table}
\renewcommand{\thetable}{S\arabic{table}}

\renewcommand{\theequation}{S\arabic{equation}}

\section{PVD Parameters}
Physical vapor deposition (PVD) parameters for the Al top layer are summarized in Table \ref{PVDParameters} below. 

\begin{table}[h]
\centering
\small
\caption{PVD process parameters and resulting Al layer thickness for different interlayer thicknesses}
\begin{tabular}{l|@{\hspace{4pt}}c@{\hspace{6pt}}c@{\hspace{6pt}}c@{\hspace{6pt}}c@{\hspace{6pt}}c@{\hspace{6pt}}c}
\hline
\textbf{ALD Thickness} & \textbf{0 nm} & \textbf{0.14 nm} & \textbf{1 nm} & \textbf{5 nm} & \textbf{10 nm} & \textbf{25 nm} \\
\hline
\noalign{\vskip 2pt}
Base Pressure [mbar] & $3.60 \times 10^{-7}$ & $9.90 \times 10^{-7}$ & $1.90 \times 10^{-6}$ & $7.30 \times 10^{-7}$ & $7.40 \times 10^{-7}$ & $2.20 \times 10^{-6}$ \\
Process Pressure [mbar] & $6.70 \times 10^{-3}$ & $6.70 \times 10^{-3}$ & $6.70 \times 10^{-3}$ & $6.70 \times 10^{-3}$ & $6.80 \times 10^{-3}$ & $6.80 \times 10^{-3}$ \\
Ar Flow Rate [sccm] & 10 & 10 & 10 & 10 & 10 & 10 \\
Deposition Time [s] & 1948 & 1948 & 1948 & 1948 & 1948 & 1948 \\
Set Current [mA] & 280 & 280 & 280 & 280 & 280 & 280 \\
Voltage M1 [V] & 460 & 458 & 458 & 453 & 452 & 452 \\
Voltage M2 [V] & 465 & 467 & 466 & 464 & 466 & 464 \\
Power M1 [W] & 129 & 128 & 128 & 127 & 127 & 127 \\
Power M2 [W] & 130 & 131 & 131 & 130 & 131 & 130 \\
\hline
Al layer thickness [nm] & $140 \pm 5$ & $133 \pm 4$ & $137 \pm 6$ & $142 \pm 5$ & $145 \pm 4$ & $153 \pm 5$ \\
\hline
\end{tabular}
\label{PVDParameters}
\end{table}




\section{Calculated surface coverage}
\begin{figure}
    \centering
    \includegraphics[width=0.8\linewidth]{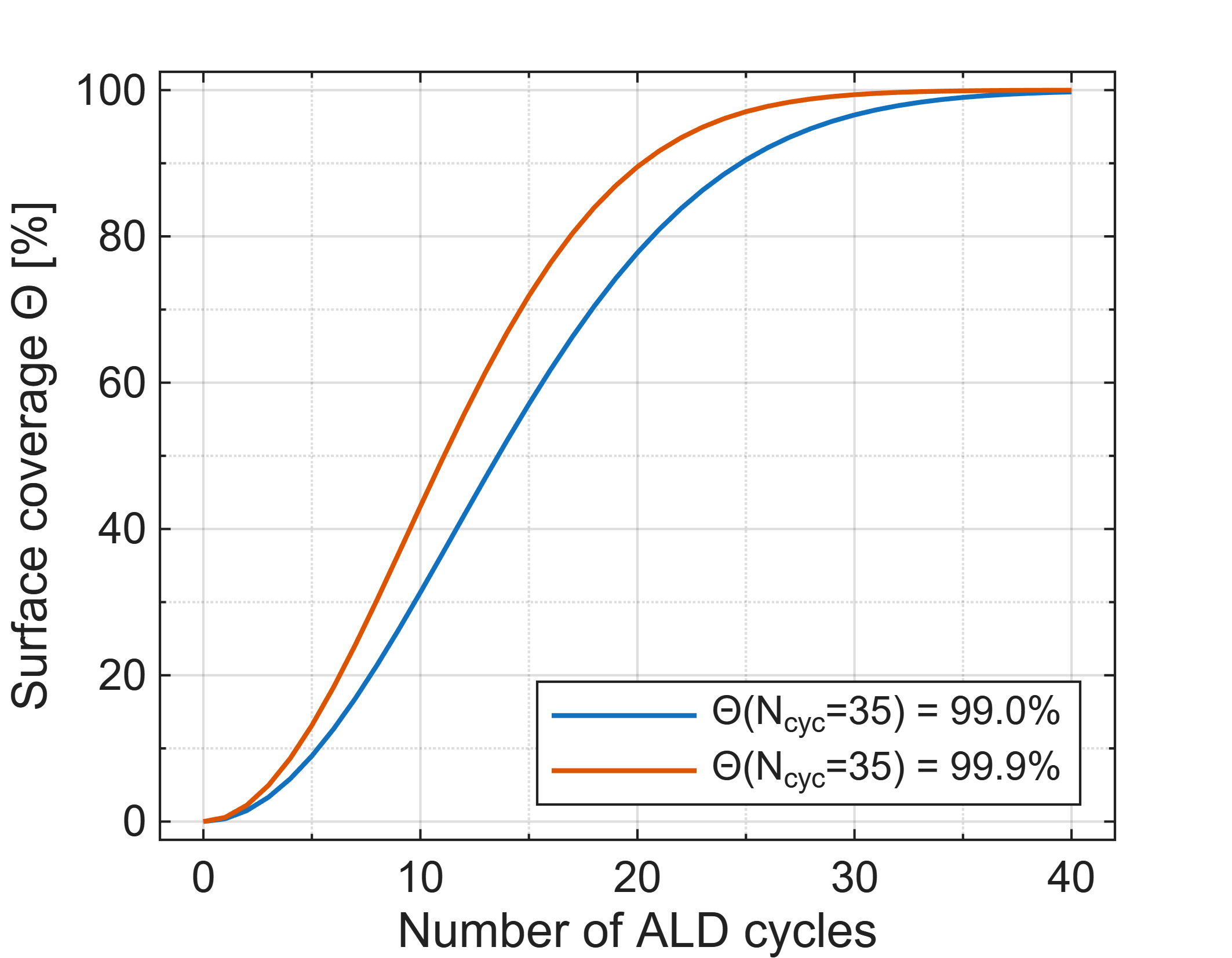}
    \caption{Surface coverage $\Theta$ [\%] as a function of ALD cycle number. Blue and orange curves correspond to lower (99\%) and upper (99.9\%) coverage limits at 35 cycles (5 nm ALD interlayer).}
    \label{fig:surface_coverage}
\end{figure}

Atomic layer deposition (ALD) surface coverage (Figure \ref{fig:surface_coverage}) was calculated using an analytical model for island growth \cite{szmyt_analytical_2026} with boundary conditions of zero and full (99-99.9\%) surface coverage $\Theta$ at 0 and 35 cycles, respectively. Note that the model assumes an ideal ALD process and a H-terminated Si substrate, possibly not capturing temperature-dependent behavior or nucleation delay of ALD on polymers \cite{astoreca_investigating_2021}. 

\section{Adhesion energy calculation}
\begin{figure}
    \centering
    \includegraphics[width=\linewidth]{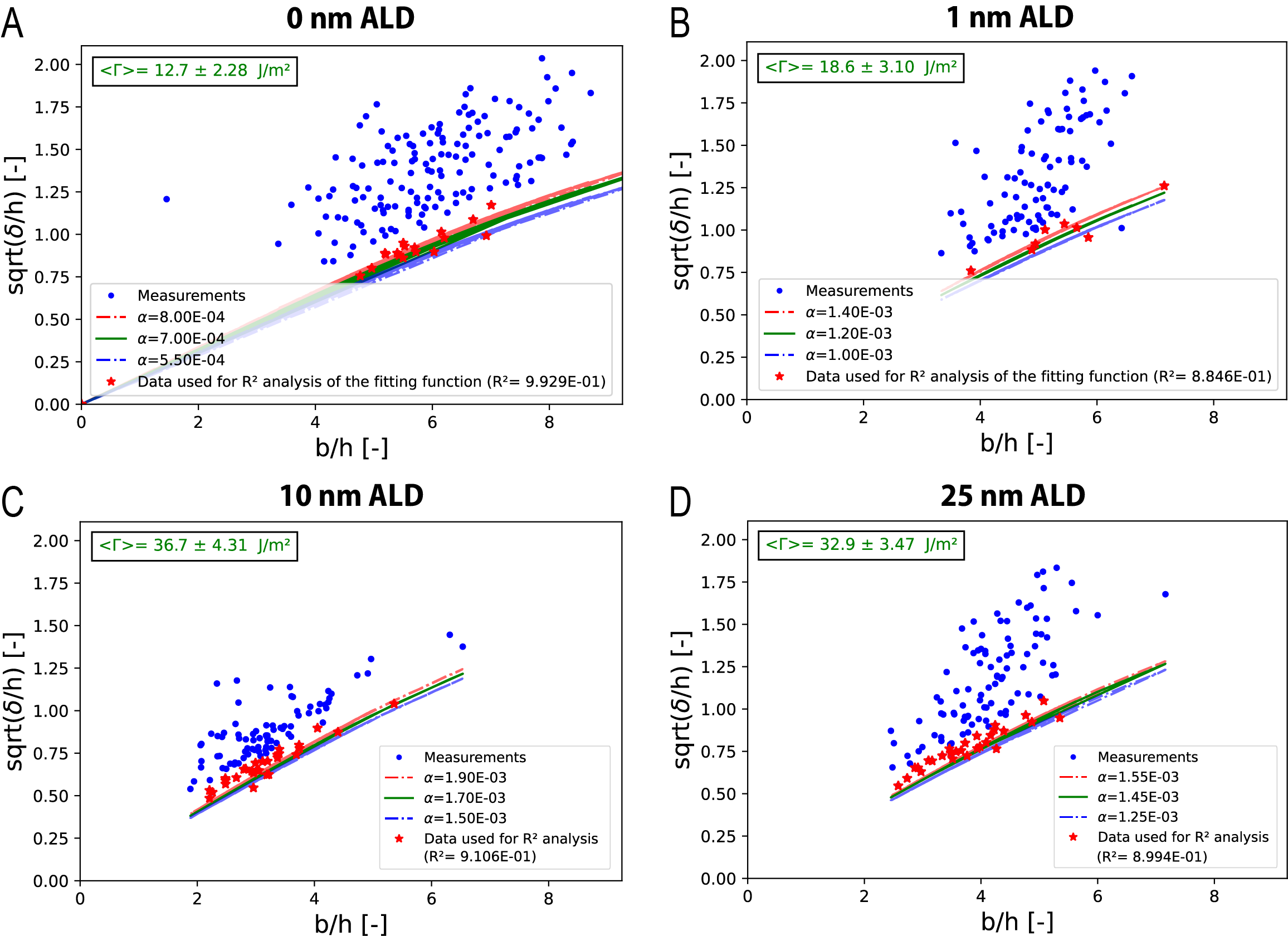}
    \caption{Adhesion analysis of 0 (A), 1 (B), 10 (C), and 25 (D) nm interlayer systems using the TID model. Upper and lower bounds for the fitted $\alpha$ value (green line) are marked with red and blue dashed lines, respectively. The data used for the R2 analysis of the fitting function is marked with star symbols.}
    \label{fig:adhesion_alpha}
\end{figure}

Buckle geometry measurements for both native and artificial interlayer systems ($\delta$ = height and \textit{b} = half width of the buckle) are reported in Figure \ref{fig:adhesion_alpha}.

Measured values can be fitted with the $\alpha$ value using the tensile induced delamination \textit{(TID)} model \cite{cordill_adhesion_2010},

\begin{equation}
    \sqrt{\frac{\delta}{h}} = (2\alpha)^{\frac{1}{4}}\frac{b}{h}\left(1+\sqrt{1+\frac{3}{4}\alpha\frac{b}{h}^4}\right)^{-\frac{1}{4}}
\end{equation}

where $\alpha$ is directly related to the adhesion energy $\Gamma$ via: 

\begin{equation}
    \alpha = \frac{4\Gamma}{hE_f'}(\frac{2}{\pi})^4
\end{equation}

with $E_f'= E_f/(1-\nu_f^2)$ ($E_f' = 7.95 \times 10^{10}$) as the modified Young's modulus to account for the Poisson effect. Average $\alpha$ values of $6.5\times10^{-4}$ (native) and $9.0\times10^{-4}$ (artificial) were used in the analysis to provide a lower bound for the adhesion energy. Average $\alpha$ values were chosen to be within 10\% deviation of the lowest data points. Upper and lower bounds for this value are shown in Figure S4. An $R^2$ fit analysis was applied to a subset of the data (red stars) to determine the fit correspondence. 

\bibliography{3_bibliography}